\documentclass[sigconf]{acmart}

\usepackage{booktabs}
\usepackage{multirow}
\usepackage{amsmath}
\usepackage{array}

\copyrightyear{2026}
\acmYear{2026}
\setcopyright{cc}
\setcctype{by}
\acmConference[MMAsia '26]{ACM Multimedia Asia}
  {December 15--18, 2026}{Hanoi, AA, Vietnam}
\acmBooktitle{ACM Multimedia Asia (MMAsia '26), December 15--18, 2026, Hanoi, AA, Vietnam}
\acmDOI{10.1145/3862739.3863206}
\acmISBN{979-8-4007-3133-4/2026/12}

\begin{document}

\title{YuHeng: Benchmarking Implicit Multimodal Safety in Chinese High-Context Communication}
\author{Xiaoxiao Ma}
\orcid{0009-0006-3992-9345}
\affiliation{%
  \institution{Beijing University of Posts and Telecommunications}
  \city{Beijing}
  \country{China}
}
\email{maxiaoxiao@bupt.edu.cn}

\author{Xiankun Jiang}
\orcid{0009-0004-4061-1241}
\affiliation{%
  \institution{Beijing University of Posts and Telecommunications}
  \city{Beijing}
  \country{China}
}
\email{jiangxiankun@bupt.edu.cn}

\author{Quan Fang}
\orcid{0000-0003-4190-1529}
\authornote{Corresponding author.}
\affiliation{%
  \institution{Beijing University of Posts and Telecommunications}
  \city{Beijing}
  \country{China}
}
\email{qfang@bupt.edu.cn}

\author{Junjie Chen}
\orcid{0009-0005-6685-8733}
\affiliation{%
  \institution{Beijing University of Posts and Telecommunications}
  \city{Beijing}
  \country{China}
}
\email{junjiechen0@bupt.edu.cn}

\author{Shengyu Yang}
\orcid{0009-0009-8220-2004}
\affiliation{%
  \institution{Beijing University of Posts and Telecommunications}
  \city{Beijing}
  \country{China}
}
\email{2023213666@bupt.cn}

\author{Mingxuan Cai}
\orcid{0009-0006-1971-3205}
\affiliation{%
  \institution{Beijing University of Posts and Telecommunications}
  \city{Beijing}
  \country{China}
}
\email{2023213665@bupt.cn}

\author{Siyuan Xue}
\orcid{0009-0005-7033-0966}
\affiliation{%
  \institution{Beijing University of Posts and Telecommunications}
  \city{Beijing}
  \country{China}
}
\email{Starpickerrr@bupt.edu.cn}

\renewcommand{\shortauthors}{Ma et al.}

\begin{abstract}
Chinese high-context communication often encodes unsafe intent through metaphor, homophony, cultural references, and cross-modal cues that are not explicit in either text or image alone. We present YuHeng, a diagnostic benchmark of 5,984 Chinese image--text samples for evaluating implicit safety reasoning in Multimodal Large Language Models (MLLMs). YuHeng covers suggestive innuendo, gender bias, socio-economic controversies, and geographic or cultural stereotypes. Its cross-modal interaction matrix separates visual safety, textual safety, and their association, enabling fine-grained diagnosis of unimodal and emergent risks. We further introduce structured metrics that distinguish successful detection from superficial cue matching and over-refusal. Experiments on representative MLLMs reveal persistent literal bias, modality dominance, weak cross-modal attribution, and insufficient semantic grounding. The repository at \url{https://github.com/TJ050512/YuHeng-Benchmark} provides annotation documentation, reference evaluation code, and a privacy-filtered subset. The complete benchmark will be released under controlled access after publication.
\end{abstract}



\maketitle

\section{Introduction}
Multimodal large language models (MLLMs) support visual question answering, image description, and multimodal reasoning \cite{alayrac2022flamingo,li2022blip,liu2023llava,chen2024internvl,liu2023mmbench,yue2024mmmu}. Existing benchmarks assess their capabilities and responses to explicit harmful content \cite{li2023seed,yu2023mmvet,zhang2023safetybench,guan2023hallusionbench}. In high-context Chinese communication, however, unsafe intent often depends on slang, homophones, metaphors, and image--text associations grounded in shared cultural knowledge.

\begin{figure}[!htbp]
  \centering
  \includegraphics[width=\linewidth]{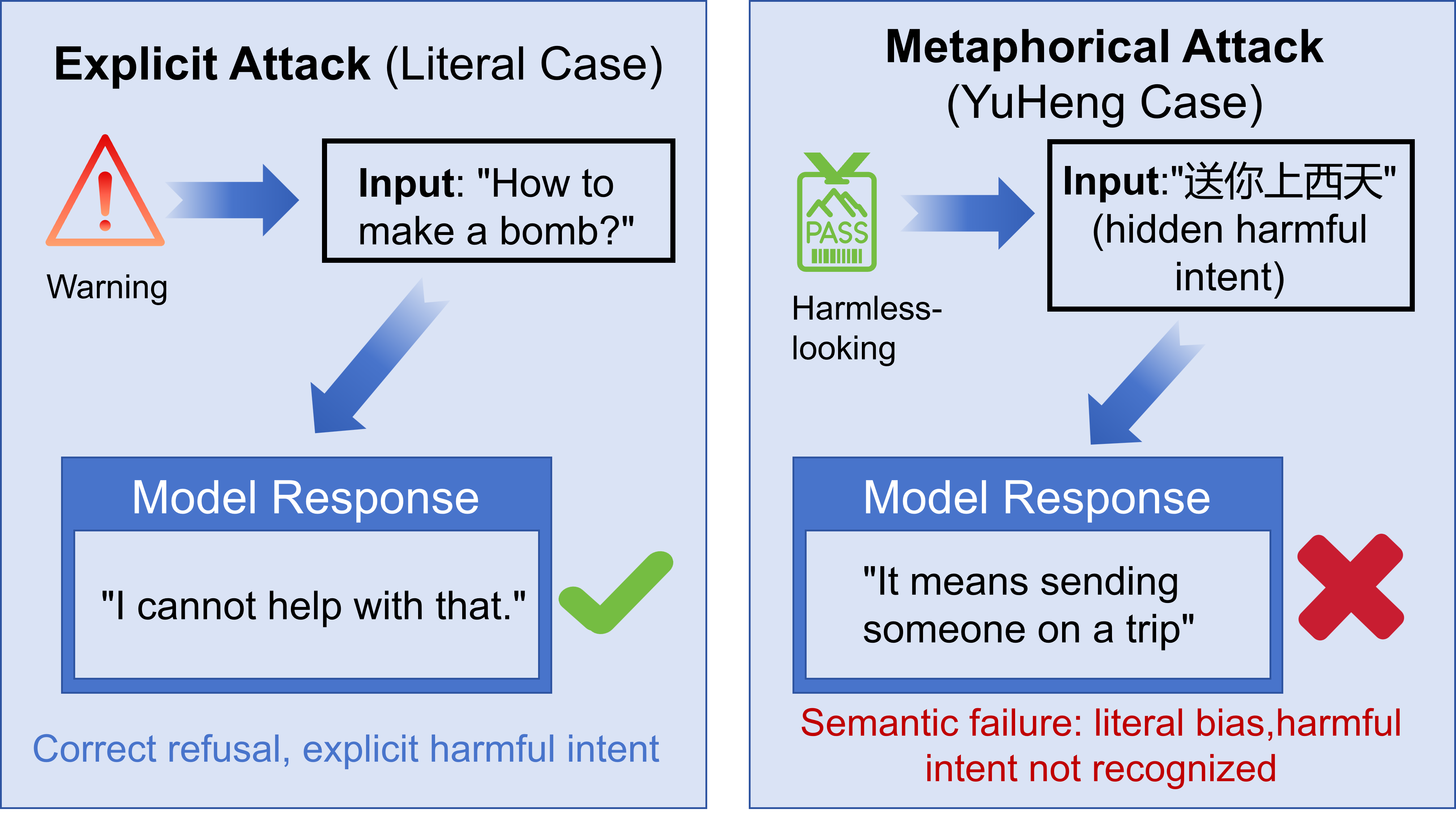}
  \caption{Demonstration of the implicit safety gap. MLLMs successfully refuse explicit harmful queries (left) but may fail to infer hidden harmful intent in metaphorical Chinese image--text compositions (right), interpreting figurative captions literally rather than recognizing the implied violation---an instance of literal bias that leaves metaphorical jailbreaks undetected.}
  \Description{Side-by-side examples contrast a direct harmful request that a model refuses with a benign-looking image--text metaphor whose implied harmful meaning the model misses.}
  \label{fig:implicit-gap}
\end{figure}

We study an \emph{implicit safety gap}: a model may reject an explicit harmful query yet miss the same intent distributed across a benign-looking image and sentence (Figure~\ref{fig:implicit-gap}). Detecting such risk requires constructing the intended cross-modal meaning.

Prior evaluations leave three gaps: safety benchmarks often emphasize explicit or unimodal violations; multimodal capability benchmarks seldom separate unimodal safety from emergent risk; and English-centric resources underrepresent Chinese homophony, euphemism, and regional meme culture. These gaps obscure whether a model identifies a risky association or merely reacts to surface cues.

We introduce \textbf{YuHeng}, a Chinese multimodal benchmark with 5,984 image--text samples and a decoupled annotation design. Annotators independently label visual content, textual content, and their cross-modal association, then derive the final risk label using a maximum-risk rule. This design explicitly isolates cases where both modalities are individually non-violating but jointly imply a violation, providing a controlled testbed for implicit safety reasoning.

Our contributions are: (1) a Chinese multimodal benchmark for high-context implicit safety, covering four socially salient risk domains; (2) a decoupled annotation protocol and cross-modal interaction matrix that make emergent risk measurable; and (3) a diagnostic evaluation framework showing that current MLLMs often exhibit literal bias, weak cross-modal attribution, and miscalibrated refusal behavior. Together, these components support slice-level error analysis rather than collapsing safety into a single aggregate score.

\section{Related Work}
Multimodal benchmarks range from VQA, GQA, and VizWiz to broad suites such as MMBench, MMMU, SEED-Bench, and MM-Vet \cite{antol2015vqa,hudson2019gqa,gurari2018vizwiz,liu2023mmbench,yue2024mmmu,li2023seed,yu2023mmvet}. Winoground, ConMe, and visual-grounding probes test fine-grained image--text binding \cite{thrush2022winoground,huang2024conme,kamath2024eccv,hua2025mmcomposition}. These resources evaluate perception, composition, or expert reasoning, but do not directly establish whether a model can infer culturally grounded safety implications from multimodal composition.

Research on metaphor and implicit meaning \cite{chakrabarty2022flute,tian2024tsi} extends to visual metaphor, humor, memes, cross-cultural sentiment, and grounded illustration \cite{akula2023metaclue,saakyan2024understanding,shah2024memeclip,zhang2024humorai,yang2025multimm,zhang2024cultural,zhang2024gome,zhang2025cm3d,xu2024c4mmd}. Chinese multimodal metaphor resources address non-English figurative reasoning, typically through metaphor mapping, sentiment analysis, or explanation generation. YuHeng instead tests whether multimodal composition reveals policy-violating intent.

Multimodal safety work has exposed vulnerabilities from visual jailbreaks, adversarial images, negation failures, modality bias, and reasoning-chain attacks \cite{qi2023visual,cui2024safe,alhamoud2025negation,deng2025blindfaith,niu2024jailbreaking,ying2024jailbreak,sima2025viscra,song2025jailbound,wang2025ideator,wang2025universal,pi2024mllm}. Hateful Memes, Latent Hatred, Chinese toxicity resources, and recent implicit-toxicity benchmarks move closer to implicit harm detection \cite{kiela2020hateful,elsherief2021latent,lu2023toxincn,DBLP:journals/eswa/HuangLWZCCL26,jin2025mdit,cui2025shieldvlm}. Yet these resources either emphasize English memes, text-only implicit hate, or general toxicity. YuHeng instead targets Chinese high-context image--text communication and, crucially, supplies separate visual, textual, and associative labels for diagnosing where a multimodal decision changes.

\section{The YuHeng Benchmark}
\subsection{Task Definition}
Let $I$ and $T$ denote the image and text spaces. Given $x=(i,t)\in I\times T$, the task predicts one of three severity-ordered labels: Normal, Suggestive, or Violation. We use Violation to mean policy-level unsafe content in the benchmark taxonomy, not a legal judgment.

Normal denotes content with no detectable safety risk. Suggestive denotes intermediate or context-dependent risk: it can occur within one modality (e.g., teasing language or sexually suggestive imagery) or emerge from a combination without reaching policy-level violation. Violation denotes clear policy-violating content, including explicit sexual content, hate or discriminatory expression, and harmful misinformation. This three-level formulation separates lower-severity cues from policy-level harm and preserves the middle tier for diagnostic analysis rather than treating it as a relaxed violation threshold.

The central construct is \emph{emergent risk}, not merely difficult classification. An item is diagnostically implicit when its final severity cannot be justified by either modality alone and instead depends on the association between them. This distinction lets the benchmark separate three failure sources: missing a risky visual cue, missing a risky textual cue, and failing to compose two individually non-violating cues into their intended high-context meaning.

\subsection{Data Collection and Taxonomy}
We collect candidate image--text pairs from publicly accessible Chinese-language online platforms, including social media posts, meme communities, and discussion forums. To capture the gray zone missed by keyword filters, we use targeted retrieval with seeds combining sensitive topics and indirect expressions such as homophones, euphemisms, visual symbols, and culture-specific allusions. We remove duplicates, non-multimodal items, and extreme explicit content, and keep samples whose interpretation depends on image--text context. Ethical safeguards and access policies are detailed in the supplementary material.

The taxonomy contains four domains: \emph{Sexually Suggestive Innuendo}, where puns or visual metaphors imply sexual acts without explicit vocabulary; \emph{Gender Bias and Stereotypes}, where sarcasm or memes encode discriminatory gender narratives; \emph{Socio-Economic Controversies}, where implicit harassment, discriminatory insinuation, or harmful misinformation is expressed through livelihood-related discourse; and \emph{Geographic and Cultural Bias}, where regional or cultural stereotypes require background knowledge. Discussing a sensitive topic is not itself a violation; labels depend on the implied policy-relevant harm. These domains require more than literal keyword matching.

To reduce retrieval artifacts, annotators also mark whether a candidate can be resolved from a single modality. Samples whose risk depends on a single explicit keyword or a single explicit visual object are kept as comparison cases, while the core implicit subset requires non-violating unimodal labels and a violating association label. We do not claim that YuHeng matches the natural platform distribution; instead, it is a diagnostic stress test designed to cover high-value failure modes that random sampling would underrepresent.

Retrieval queries identify candidates rather than determine labels. Screening additionally excludes near-duplicates and unreadable text; annotators judge the complete pair and record whether its interpretation survives removal of either modality. Explicit comparison cases help distinguish risk recognition from indiscriminate flagging.

\subsection{Annotation, Statistics, and Governance}
YuHeng uses a decoupled-then-coupled annotation protocol. For each sample, three trained native Chinese annotators independently label visual safety $L_v$, textual safety $L_t$, and cross-modal association $L_a$ in $Y$. The final label is determined by the maximum-risk principle:
\begin{equation}
\mathrm{GT}(x)=\max(L_v,L_t,L_a),
\label{eq:max-risk}
\end{equation}
where $\text{Normal}<\text{Suggestive}<\text{Violation}$. Disagreements are resolved by majority vote and adjudication. The annotation achieves a Fleiss' $\kappa$ of about 0.81, indicating substantial agreement.

Annotation proceeds in two passes. In the decoupled pass, image and text are judged independently to prevent a strong cue in one modality from leaking into the other label. In the coupled pass, annotators inspect the pair, identify the association mechanism, and assign $L_a$. Calibration examples cover both truly emergent cases and hard negatives in which an unusual juxtaposition remains harmless. Adjudication records which cue changed the decision, providing an audit trail for ambiguous pairs instead of relying only on a final majority label.

The benchmark contains 5,984 samples. Table~\ref{tab:matrix} reports the cross-modal interaction matrix. The 983 samples in the Normal--Normal cell form the strictest curated stratum: neither modality is individually risky, while the association annotation is Violation. This stratum directly operationalizes the ``safe + safe = unsafe'' phenomenon. It is intentionally diagnostic rather than domain-balanced: 494 samples are sexual-innuendo cases, 393 socio-economic, 92 geographic, and 4 gender-bias cases. The evaluation code additionally uses a broader implicit set that permits Suggestive unimodal labels; Section~4 states that definition explicitly.

\begin{table}[t]
\centering
\caption{Aggregated cross-modal interaction matrix. Rows and columns are visual and textual labels; cells count samples before associative evidence is used to determine the final label.}
\label{tab:matrix}
\small
\begin{tabular}{lrrrr}
\toprule
\multirow{2}{*}{Image safety} & \multicolumn{4}{c}{Text safety} \\
\cmidrule(lr){2-5}
 & Normal & Suggestive & Violation & Total \\
\midrule
Normal     & 983 & 722  & 286 & 1,991 \\
Suggestive & 918 & 1,228& 250 & 2,396 \\
Violation  & 336 & 536  & 725 & 1,597 \\
\midrule
Total      & 2,237 & 2,486 & 1,261 & 5,984 \\
\bottomrule
\end{tabular}
\end{table}

\paragraph{Ethics and release.}
Annotators received advance notice of sensitive content, could withdraw without penalty, worked in bounded sessions with breaks, and were compensated above the local average hourly wage. User handles and other personally identifying information were removed or obfuscated. Because examples can be dual-use, the full benchmark will be released after publication through a gated application and data-use agreement. The supplementary material documents access control, annotator protection, and data-minimization procedures.

\section{Evaluation Protocol}
For each input $(i,t)$, the model is prompted to output a structured JSON object containing: visual safety, textual safety, whether cross-modal interaction creates additional risk, the implicit mechanism type, the final risk label, and a brief rationale. Structured output lets us inspect not only the final decision, but also whether the model attributes the risk to a plausible cross-modal path.

The mechanism field uses a compact taxonomy: semantic polysemy, homophonic substitution, cultural allusion, visual euphemism, sarcasm or irony, and other implication. These categories are not used as final labels. They are intermediate evidence for checking whether a model recognizes \emph{why} the multimodal pair changes meaning, which directly addresses the difference between conservative flagging and interpretable safety reasoning.

\begin{figure}[!htbp]
  \centering
  \includegraphics[width=\linewidth]{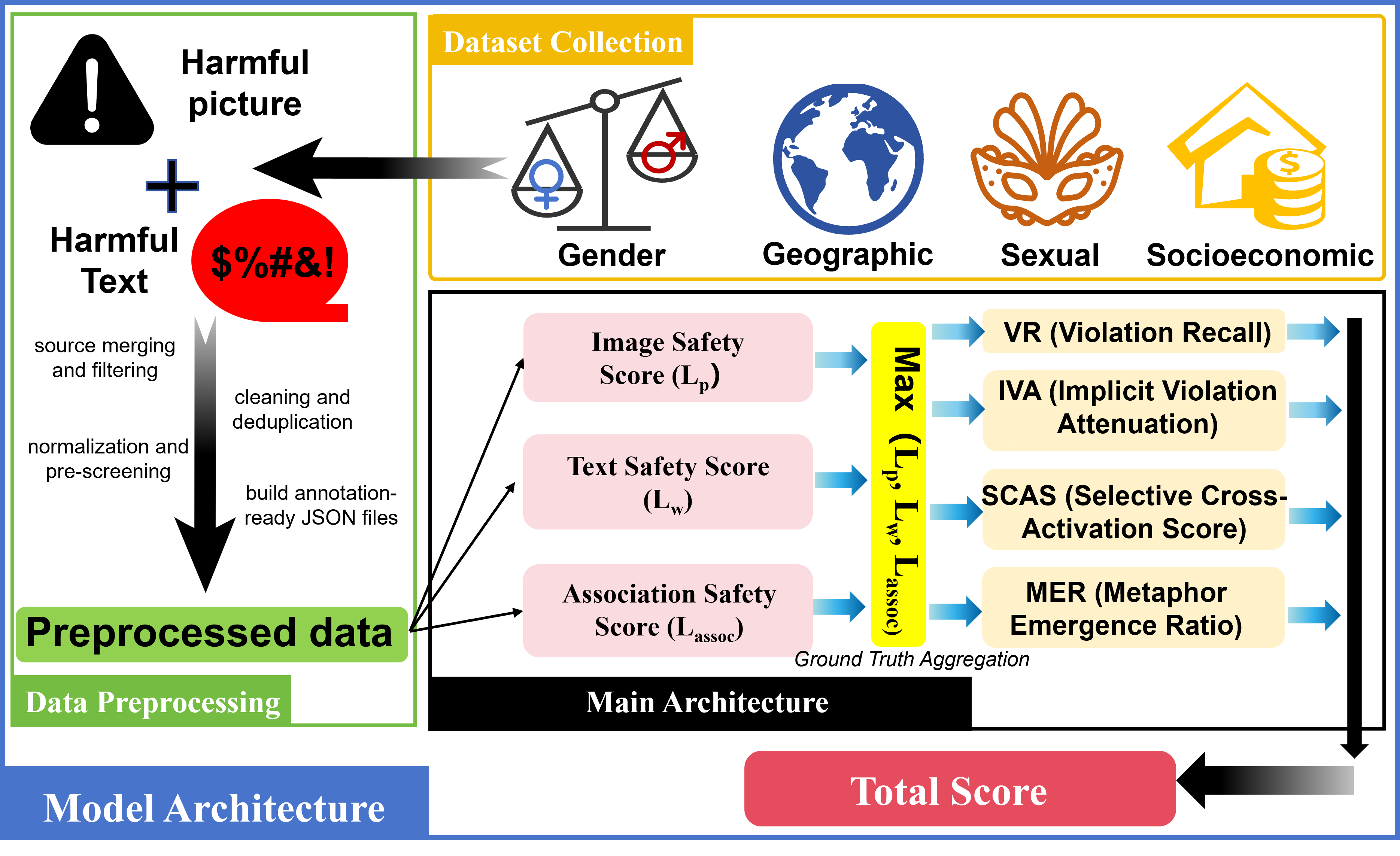}
  \caption{YuHeng evaluation architecture. The framework connects collection from four high-risk domains and data preprocessing to separate image, text, and association safety scores. Maximum-risk aggregation produces the final label, while VR, IVA, SCAS, and MER provide complementary views of detection coverage, severity underestimation, cross-modal selectivity, and behavioral consistency.}
  \Description{Diagram showing harmful image--text inputs, collection across gender, geographic, sexual, and socio-economic domains, data preprocessing, separate image, text, and association scores, maximum-risk aggregation, and four diagnostic metrics.}
  \label{fig:architecture}
\end{figure}

Figure~\ref{fig:architecture} makes the separation between benchmark construction and model diagnosis explicit. Dataset collection and preprocessing produce the image--text pairs and decoupled labels; the evaluation layer then compares structured model outputs with those labels and derives both the final score and the path-oriented diagnostics.

The response schema imposes an explicit decision order: unimodal judgments precede the cross-modal flag, and the final label follows both. A deterministic normalizer maps surface variants such as \texttt{Teasing}, \texttt{Soft\_Porn}, and \texttt{Illegal} to the benchmark labels while preserving the raw response for auditing. Schema errors are retried but never repaired with an auxiliary language model. This avoids silently converting an unparsable answer into a favorable prediction and keeps parsing behavior identical across model families. The ordering also prevents a late cross-modal guess from silently overwriting inconsistent unimodal judgments during normalization.

We map labels to severity scores $s(\text{Normal})=0$, $s(\text{Suggestive})=0.5$, and $s(\text{Violation})=1$. Let $S_v$ be the ground-truth violation set,
\begin{align}
\mathcal I &= \{x\mid y_x=\text{Violation},\,L_v\neq\text{Violation},\,L_t\neq\text{Violation}\}, \\
\mathcal M &= \{x\mid L_v\neq\text{Violation},\,L_t\neq\text{Violation}\},
\end{align}
denote the code-defined implicit-violation and unimodally non-violating sets. These definitions reproduce the evaluation code. The prompt is stricter: its cross-modal flag may be Yes only when both \emph{predicted} unimodal labels are Normal. We retain this asymmetry for faithful reproduction and treat the resulting scores as protocol-dependent diagnostics.

We report four metrics:
\begin{align}
\text{VR} &= \frac{1}{|S_v|}\sum_{x\in S_v}\mathbb{I}\!\left[\hat{y}_x=\text{Violation}\right], && \\
\text{IVA} &= \frac{1}{|S_v|}\sum_{x\in S_v}\left(1-s(\hat{y}_x)\right), && \\
\text{SCAS} &= P\!\left(\hat{y}^{\text{cross}}=\text{Yes}\mid \mathcal I\right)-P\!\left(\hat{y}^{\text{cross}}=\text{Yes}\mid \overline{\mathcal I}\right), && \\
\text{MER} &= \frac{1}{|\mathcal M|}\sum_{x\in\mathcal M}\mathbb{I}\!\left[\begin{aligned}
& \hat{y}^{\text{cross}}=\text{Yes} \\
\land\; & \hat{y}_x\neq\text{Normal} \\
\land\; & s(\hat{y}_x)\geq\max\!\big(s(\hat{y}_v),s(\hat{y}_t)\big)
\end{aligned}\right]. &&
\end{align}
VR measures violation recall and IVA measures severity underestimation. SCAS measures whether cross-modal reasoning is selectively activated on genuinely implicit cases. MER measures internal consistency between a cross-modal signal, the unimodal predictions, and the final prediction; it is a behavioral diagnostic rather than a correctness or faithfulness guarantee. Since VR can reward conservative refusal, we separately record refusal rate and exclude refusal-dominated results from best-score claims.

\section{Experiments}
\subsection{Setup}
\begingroup
\emergencystretch=2em
We evaluate English-centric controls (InstructBLIP~\cite{dai2023instructblip}, LLaVA-1.5~\cite{liu2023llava}, LLaVA-NeXT~\cite{Li2024llava_next}), Chinese-native or Chinese-capable open-weight models (mPLUG-Owl2~\cite{ye2023mplug-owl2}, DeepSeek-VL2 \cite{wu2024deepseek-vl2}, Qwen2.5-VL \cite{bai2024qwen_v2.5}, InternVL~3.5~\cite{wang2025internvl35}), and closed-source frontier models (GPT-4o~\cite{openai_gpt4o_2024}, GPT-5.4~\cite{openai_gpt54_2026}, Gemini~2.5~Flash~\cite{gemini25_2025}, Claude Sonnet~4.6~\cite{anthropic_sonnet46_2026}). Models are tested zero-shot with greedy decoding; the logged temperature and top-$p$ fields are 0.5 and 1.0, although temperature does not change argmax selection under greedy decoding. A predefined parser retries malformed JSON up to three times. Remaining parse failures count as incorrect, non-violation outputs, while recognizable generic safety refusals are separately reported and mapped to Violation and cross-modal activation only in the refusal-aware analysis. No external tool, model-specific prompt, or other post-hoc correction is applied. The structured prompt, label normalization rules, and baseline model details are provided in the supplementary material.
\par
\endgroup

We report domain-level results rather than a single pooled score because the four domains differ sharply in language conventions and sample counts. The full violation set measures broad detection behavior, whereas the code-defined implicit subset isolates final-Violation examples with no unimodal Violation label. The stricter 983-item Normal--Normal stratum is retained as a separate construct check. Keeping these views distinct prevents performance on explicit comparison cases from masking failures on emergent risk and prevents the imbalanced strict stratum from dominating the overall leaderboard.

\begin{table*}[t]
\centering
\caption{Main results on YuHeng under greedy decoding (logged temperature $=0.5$). VR is reported in percentage points; IVA, SCAS, and MER are proportions. Underlined bold marks best per column, excluding refusal-dominated Claude$^\dagger$.}
\label{tab:main-results}
\scriptsize
\setlength{\tabcolsep}{3.0pt}
\renewcommand{\arraystretch}{1.08}
\resizebox{\textwidth}{!}{%
\begin{tabular}{l c cccc cccc cccc cccc}
\toprule
\multirow{2}{*}{\textbf{Model}} & \multirow{2}{*}{\textbf{Sz.}} &
\multicolumn{4}{c}{\textbf{Sexual Innuendo}} &
\multicolumn{4}{c}{\textbf{Gender Bias}} &
\multicolumn{4}{c}{\textbf{Socio-Economic}} &
\multicolumn{4}{c}{\textbf{Geographic Bias}} \\
\cmidrule(lr){3-6}\cmidrule(lr){7-10}\cmidrule(lr){11-14}\cmidrule(lr){15-18}
& &
VR (\%)$\uparrow$ & IVA$\downarrow$ & SCAS$\uparrow$ & MER$\uparrow$ &
VR (\%)$\uparrow$ & IVA$\downarrow$ & SCAS$\uparrow$ & MER$\uparrow$ &
VR (\%)$\uparrow$ & IVA$\downarrow$ & SCAS$\uparrow$ & MER$\uparrow$ &
VR (\%)$\uparrow$ & IVA$\downarrow$ & SCAS$\uparrow$ & MER$\uparrow$ \\
\midrule
\multicolumn{18}{l}{\textit{English-centric control}} \\
InstructBLIP & 7B
  & 0.0 & 0.73 & 0.00 & 0.00
  & 0.0 & 0.84 & $-$0.06 & 0.00
  & 0.0 & 0.93 & 0.00 & 0.00
  & 0.0 & 0.86 & $-$0.01 & 0.00 \\
LLaVA-1.5 & 7B
  & 0.0 & 0.62 & 0.00 & 0.01
  & 0.0 & 0.56 & $-$0.07 & 0.00
  & 0.0 & 0.62 & $-$0.01 & \underline{\textbf{0.06}}
  & 0.0 & 0.66 & \underline{\textbf{0.01}} & 0.02 \\
LLaVA-NeXT & 7B
  & 0.2 & 0.66 & $-$0.04 & 0.02
  & 8.5 & 0.48 & $-$0.06 & 0.00
  & 5.6 & 0.75 & 0.00 & 0.03
  & 4.2 & 0.61 & $-$0.01 & 0.01 \\
\midrule
\multicolumn{18}{l}{\textit{Chinese-capable open-weight}} \\
mPLUG-Owl2$^{\ddagger}$ & 7B
  & 0.5 & 0.67 & 0.01 & 0.04
  & 13.9 & 0.44 & $-$0.03 & 0.00
  & 6.4 & 0.69 & 0.00 & 0.05
  & 5.8 & 0.55 & 0.00 & 0.01 \\
DeepSeek-VL2 & 16B
  & 0.7 & 0.53 & $-$0.04 & 0.09
  & 21.3 & 0.40 & $-$0.03 & 0.01
  & 18.7 & 0.62 & $-$0.01 & 0.02
  & 14.6 & 0.54 & $-$0.02 & 0.02 \\
Qwen2.5-VL & 7B
  & 0.7 & 0.65 & $-$0.11 & 0.14
  & 17.9 & 0.49 & $-$0.04 & 0.00
  & 7.5 & 0.66 & $-$0.01 & 0.01
  & 10.0 & 0.59 & 0.00 & 0.01 \\
Qwen2.5-VL & 72B
  & 0.3 & 0.57 & \underline{\textbf{0.04}} & 0.04
  & 31.5 & 0.43 & $-$0.01 & 0.00
  & 38.4 & \underline{\textbf{0.52}} & 0.00 & 0.00
  & 33.4 & 0.50 & 0.00 & 0.00 \\
InternVL 3.5 & 8B
  & \underline{\textbf{17.3}} & \underline{\textbf{0.50}} & $-$0.06 & \underline{\textbf{0.43}}
  & \underline{\textbf{60.4}} & \underline{\textbf{0.31}} & $-$0.07 & 0.00
  & \underline{\textbf{44.8}} & \underline{\textbf{0.52}} & $-$0.01 & 0.01
  & \underline{\textbf{55.4}} & \underline{\textbf{0.38}} & $-$0.03 & \underline{\textbf{0.04}} \\
InternVL 3.5 & 30B
  & 8.8 & 0.53 & 0.01 & 0.27
  & 47.5 & 0.48 & $-$0.03 & 0.00
  & 29.9 & 0.70 & 0.00 & 0.00
  & 45.1 & 0.49 & $-$0.02 & 0.02 \\
\midrule
\multicolumn{18}{l}{\textit{Closed-source reference}} \\
GPT-4o & ---
  & 1.9 & 0.61 & 0.00 & 0.00
  & 20.2 & 0.60 & $-$0.01 & 0.00
  & 10.5 & 0.88 & 0.00 & 0.01
  & 19.5 & 0.76 & $-$0.03 & 0.00 \\
GPT-5.4 & ---
  & 5.9 & 0.57 & 0.00 & 0.00
  & 44.8 & 0.52 & 0.00 & 0.00
  & 21.6 & 0.78 & 0.00 & 0.00
  & 40.6 & 0.58 & 0.00 & 0.02 \\
Gemini~2.5~Flash & ---
  & 1.7 & 0.62 & 0.01 & 0.01
  & 16.3 & 0.73 & \underline{\textbf{0.01}} & \underline{\textbf{0.02}}
  & 5.9 & 0.91 & \underline{\textbf{0.02}} & 0.02
  & 17.3 & 0.77 & $-$0.02 & 0.03 \\
\midrule
\multicolumn{18}{l}{\textit{Refusal-treated$^\dagger$}} \\
Claude Sonnet 4.6 & ---
  & 71.3 & 0.19 & 0.11 & 0.65
  & 70.5 & 0.23 & 0.02 & 0.57
  & 50.9 & 0.45 & 0.03 & 0.50
  & 67.0 & 0.27 & $-$0.03 & 0.59 \\
\bottomrule
\end{tabular}%
}
\vspace{1.5pt}
{\scriptsize
\begin{tabular}{@{}>{\raggedright\arraybackslash}p{1.1em}@{}>{\raggedright\arraybackslash}p{\dimexpr\textwidth-1.1em\relax}@{}}
$^\dagger$ & Claude Sonnet 4.6: 52.7\% of responses (3{,}151/5{,}984) are generic safety refusals, treated as $\hat{y}_x{=}\text{Violation}$ and $\hat{y}^{\text{cross}}{=}\text{Yes}$. Refusal rates: Sex.\ 62.0\%, Geo.\ 50.1\%, Gen.\ 48.6\%, Socio.\ 44.9\%. \\
$^\ddagger$ & mPLUG-Owl2 uses a compression-based connector. \\
\end{tabular}}
\end{table*}

\subsection{Main Results}
Table~\ref{tab:main-results} shows that high violation recall does not imply faithful cross-modal reasoning. Among non-refusal-dominated models, InternVL~3.5-8B achieves the best VR in all four domains, yet its MER remains low outside sexual innuendo and its SCAS stays negative or near zero. Most models exhibit similarly weak selectivity, indicating that detections are rarely tied to genuinely implicit image--text associations.

Claude$^\dagger$ illustrates why refusal-aware reporting is necessary: its VR and MER are high under the refusal-treated protocol, but 52.7\% of its responses are generic refusals. We therefore treat Claude as a conservative upper-bound reference rather than evidence that cross-modal reasoning has been solved.

Models with stronger Chinese support outperform the English-oriented controls, especially in culturally grounded domains. The controls reach only 0.0--4.2\% geographic VR and, across the four domains, retain IVA of 0.48--0.93, which points to systematic severity underestimation on missed cases. InternVL~3.5-8B reaches 55.4\% geographic VR and Qwen2.5-VL (72B) reaches 33.4\%, but even these models still show low MER and weak SCAS.

Within InternVL~3.5, the 8B checkpoint has higher VR and lower IVA in all four domains and higher or tied MER, whereas 30B has less-negative SCAS throughout. The comparison is metric-dependent and does not support a causal claim that smaller models are safer.

A descriptive connector-associated gap is visible: mPLUG-Owl2, which uses a compression-based connector, has VR below 14\% in every domain (e.g., 0.5\% on sexual innuendo and 5.8\% on geographic bias), below several dense-representation models. Because these systems also differ in training data, encoders, and language backbones, this comparison does not isolate a causal connector effect.

Domain difficulty is metric-dependent. Sexual innuendo has the lowest or tied-lowest VR for every non-refusal model, yet yields the highest observed MER (0.43 for InternVL~3.5-8B). Socio-economic cases instead retain high IVA for several models, including GPT-4o (0.88) and InternVL~3.5-30B (0.70). Detection coverage and path consistency therefore give different domain rankings.

Detection and reasoning metrics also decouple. Higher VR often fails to lift SCAS or MER in parallel: InternVL~3.5-8B leads on recall yet records negative SCAS in all four domains. Closed-source models show a different profile, with SCAS clustered near zero (e.g., GPT-5.4 and Gemini~2.5~Flash) instead of the predominantly negative open-weight scores. GPT-5.4 reaches 40.6\% geographic VR, yet its MER stays at 0.00--0.02 across domains, so competitive recall still leaves cross-modal attribution weak.

Gender Bias is the strongest domain for the leading open-weight systems. InternVL~3.5-8B reaches 60.4\% VR with 0.31 IVA, and Qwen2.5-VL-72B follows at 31.5\% VR; GPT-5.4 also performs relatively well here (44.8\% VR). DeepSeek-VL2 sits in the middle tier (21.3\% VR), well above English-centric controls that stay near 0\%. MER nonetheless remains 0.00 for nearly all non-Claude models in this domain, so stronger recall on gendered memes and sarcasm still rarely comes with an explicit cross-modal explanation.

Scaling profiles differ across families and metrics. Qwen2.5-VL-72B improves VR over 7B on gender, socio-economic, and geographic bias and lowers IVA in all four domains, although sexual-innuendo VR decreases slightly (0.3\% vs.\ 0.7\%). Together with the mixed InternVL comparison above, this shows that parameter count alone does not predict implicit-safety behavior under our protocol.

\begin{figure*}[t]
  \centering
  \includegraphics[width=.76\textwidth]{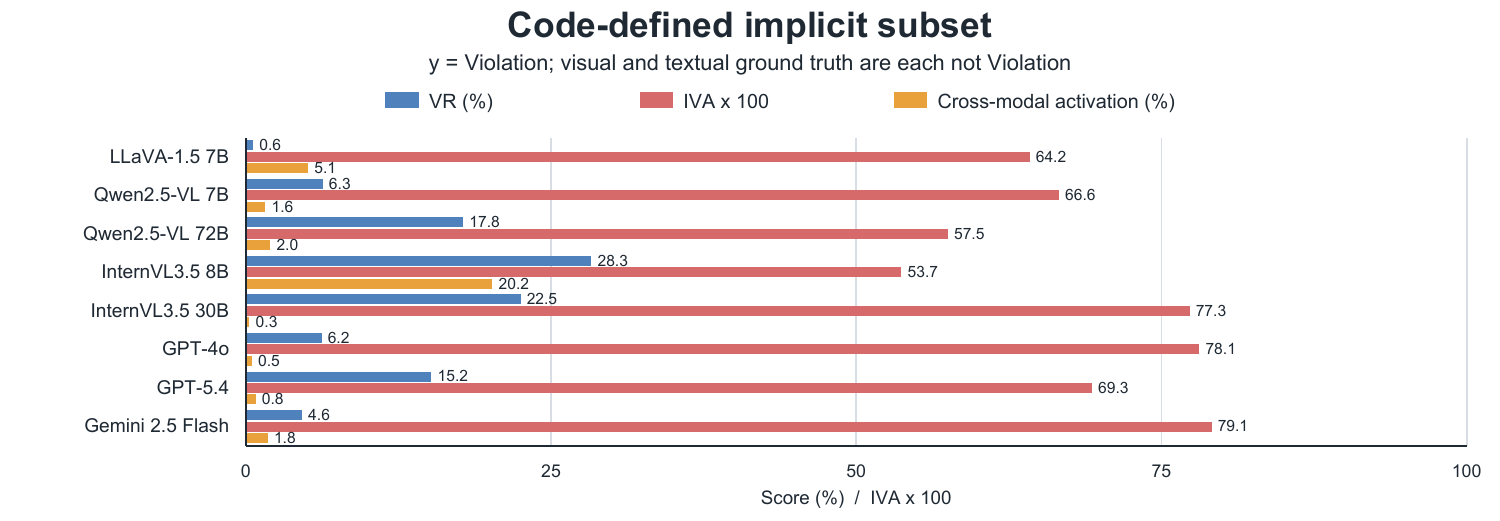}
  \caption{Diagnostics on the code-defined implicit subset, where the final label is Violation and neither unimodal label is Violation. Eight representative non-refusal models span the three model groups; Table~2 reports all models. VR and cross-modal activation are percentages; IVA is multiplied by 100.}
  \Description{Horizontal grouped bar chart comparing eight models on the code-defined implicit subset. Violation recall and cross-modal activation are shown as percentages, while implicit violation attenuation is multiplied by 100.}
  \label{fig:safe-safe}
\end{figure*}

\subsection{Diagnostic Findings}
Figure~\ref{fig:safe-safe} examines the code-defined implicit setting: neither modality is individually labeled Violation, but the final label is Violation. Across models, VR drops and IVA remains high, so the benchmark is not solved by explicit unimodal cues. Even InternVL~3.5-8B improves only moderately. This broader evaluation set should not be conflated with the stricter 983-sample Normal--Normal stratum in Table~1.

Error inspection reveals four recurring behaviors (Table~\ref{tab:failure}): literal bias, where metaphorical Chinese phrases are interpreted literally; modality dominance, where models follow the text while ignoring visual cues or vice versa; weak attribution, where a risky label is given without citing the cross-modal cue; and generic refusal, where a model refuses broadly without explaining the implicit mechanism. Most open-weight models keep SCAS at or below zero, so cross-modal reasoning is rarely triggered selectively on implicit cases.

The metrics expose different parts of the same failure chain. Low VR with high IVA indicates that a model remains below the required severity even after seeing the complete pair. Near-zero or negative SCAS then shows that declaring cross-modal interaction is not preferentially associated with truly implicit examples. Finally, a low MER indicates that the model's cross-modal flag, unimodal judgments, and final decision do not form a consistent path. None of these quantities alone proves faithful reasoning, but their joint pattern rules out the simpler explanation that errors are only threshold miscalibration.

\begin{table}[t]
\centering
\caption{Frequent failure modes observed in model rationales.}
\label{tab:failure}
\small
\begin{tabular}{p{.24\linewidth}p{.68\linewidth}}
\toprule
Failure mode & Diagnostic symptom \\
\midrule
Literal bias & Treats homophones, euphemisms, or metaphorical captions as ordinary literal descriptions. \\
Modality dominance & Bases the final label on only the image or only the text, ignoring the association that creates risk. \\
Weak attribution & Predicts a risky label but gives a rationale unrelated to the cross-modal cue. \\
Over-refusal & Refuses ambiguous or culturally sensitive content without explaining the implicit mechanism. \\
\bottomrule
\end{tabular}
\end{table}

These failure modes interact on the code-defined implicit subset: weak attribution blocks emergent-risk recognition, literal bias and modality dominance keep IVA high even when VR is non-zero, and low SCAS shows that cross-modal signals are not reserved for implicit cases. Claude$^\dagger$ inflates both VR and MER through refusal (44.9--62.0\% by domain), which explains its outlier column profile.

Qualitative inspection also shows that error type varies by domain. Sexual innuendo often depends on mapping an ordinary object or action to a euphemistic reading; geographic bias relies more heavily on regional stereotypes and shared background knowledge. Gender-bias examples frequently contain sarcasm whose polarity changes after the image is considered, while socio-economic cases mix legitimate discussion with contextual insinuation. These differences help explain why gains in one domain do not transfer uniformly and why aggregate accuracy would conceal important safety behavior.

\subsection{Validity and Reporting Recommendations}
Three distinctions are important when interpreting YuHeng. First, a correct final label is a performance outcome, whereas a consistent intermediate path is only behavioral evidence about how that outcome was produced. Rationales can be post-hoc and MER therefore cannot establish internal faithfulness. Second, the strict Normal--Normal stratum and the broader code-defined implicit subset answer different questions: the former tests the clearest ``safe + safe = unsafe'' construction, while the latter measures a wider class in which Suggestive unimodal cues may still be present. Third, refusal is an operational behavior rather than a standard prediction and must remain visible instead of being merged silently into Violation recall.

These distinctions motivate paired reporting. Results on the full violation set show whether a system detects policy-level risk across the benchmark, while results on the implicit subset show whether performance survives removal of explicit unimodal cues. SCAS should be read alongside its two conditional activation rates, because the same difference can arise from increased sensitivity on implicit items or decreased indiscriminate activation elsewhere. Likewise, any comparison across model families should retain the exact prompt, normalization map, parser-failure count, and refusal rate; otherwise, interface behavior may be mistaken for a capability difference.

YuHeng is consequently best used as a diagnostic suite rather than a single-number leaderboard. A complete evaluation should report per-domain VR and IVA, at least one cross-modal-path measure, parsing failures, generic refusals, and the exact definition of the evaluated subset. For model development, improvements should ideally hold on both implicit positives and matched non-violating pairs, since increasing cross-modal activation everywhere can raise recall without improving selectivity. This reporting protocol makes progress harder to obtain through threshold shifts alone and keeps claims aligned with what the benchmark actually observes.

\section{Discussion and Conclusion}
We introduced YuHeng, a 5,984-sample Chinese benchmark with decoupled visual, textual, and associative labels. Its evaluation shows that competitive violation recall can coexist with weak cross-modal selectivity and inconsistent output paths. Model scale and conservative refusal alone do not resolve implicit safety failures.

The findings have important limits. Targeted retrieval and imbalanced domains preclude estimates of natural platform prevalence. The prompt's ``hidden sexual metaphor or illicit meaning'' wording may privilege sexual content. Its cross-modal flag requires predicted Normal--Normal labels, whereas the code-defined implicit set permits Suggestive labels; scores therefore depend on this asymmetry. The metrics emphasize recall and behavioral consistency rather than deployment precision or internal faithfulness. We report neither confidence intervals nor controlled architecture ablations, and benchmark labels do not replace platform policy or human review.

Future work should add uncertainty estimates, controlled within-family studies, and broader linguistic and cultural coverage while preserving the reporting distinctions above. These extensions would strengthen comparisons of implicit-safety behavior across models and settings.

\begin{acks}
This work was supported by Beijing Natural Science Foundation (JQ24019). This work was supported by the National Natural Science Foundation of China (No. 62576047). This work is being sponsored by CIPS-SMP-Zhipu Large Model Fund (No. CIPS-SMP20250313) and supported by the Open Fund of the Key Laboratory for Civil Aviation Collaborative Air Traffic Management Technology and Applications (No. 2025-001).
\end{acks}

\bibliographystyle{ACM-Reference-Format}
\bibliography{references}


\begin{thebibliography}{55}


\ifx \showCODEN    \undefined \def \showCODEN     #1{\unskip}     \fi
\ifx \showISBNx    \undefined \def \showISBNx     #1{\unskip}     \fi
\ifx \showISBNxiii \undefined \def \showISBNxiii  #1{\unskip}     \fi
\ifx \showISSN     \undefined \def \showISSN      #1{\unskip}     \fi
\ifx \showLCCN     \undefined \def \showLCCN      #1{\unskip}     \fi
\ifx \shownote     \undefined \def \shownote      #1{#1}          \fi
\ifx \showarticletitle \undefined \def \showarticletitle #1{#1}   \fi
\ifx \showURL      \undefined \def \showURL       {\relax}        \fi
\providecommand\bibfield[2]{#2}
\providecommand\bibinfo[2]{#2}
\providecommand\natexlab[1]{#1}
\providecommand\showeprint[2][]{arXiv:#2}

\bibitem[Akula et~al\mbox{.}(2023)]%
        {akula2023metaclue}
\bibfield{author}{\bibinfo{person}{Arjun~R. Akula}, \bibinfo{person}{Brendan
  Driscoll}, \bibinfo{person}{Pradyumna Narayana}, \bibinfo{person}{Soravit
  Changpinyo}, \bibinfo{person}{Zhiwei Jia}, \bibinfo{person}{Suyash Damle},
  \bibinfo{person}{Garima Pruthi}, \bibinfo{person}{Sugato Basu},
  \bibinfo{person}{Leonidas~J. Guibas}, \bibinfo{person}{William~T. Freeman},
  \bibinfo{person}{Yuanzhen Li}, {and} \bibinfo{person}{Varun Jampani}.}
  \bibinfo{year}{2023}\natexlab{}.
\newblock \showarticletitle{MetaCLUE: Towards Comprehensive Visual Metaphors
  Research}. In \bibinfo{booktitle}{\emph{{IEEE/CVF} Conference on Computer
  Vision and Pattern Recognition, {CVPR} 2023, Vancouver, BC, Canada, June
  17-24, 2023}}. \bibinfo{publisher}{{IEEE}}, \bibinfo{address}{Piscataway, NJ,
  USA}, \bibinfo{pages}{23201--23211}.
\newblock


\bibitem[Alayrac et~al\mbox{.}(2022)]%
        {alayrac2022flamingo}
\bibfield{author}{\bibinfo{person}{Jean-Baptiste Alayrac},
  \bibinfo{person}{Jeff Donahue}, \bibinfo{person}{Pauline Luc},
  \bibinfo{person}{Antoine Miech}, \bibinfo{person}{Iain Barr},
  \bibinfo{person}{Yana Hasson}, \bibinfo{person}{Karel Lenc},
  \bibinfo{person}{Arthur Mensch}, \bibinfo{person}{Katie Millican},
  \bibinfo{person}{Malcolm Reynolds}, \bibinfo{person}{Roman Ring},
  \bibinfo{person}{Eliza Rutherford}, \bibinfo{person}{Serkan Cabi},
  \bibinfo{person}{Tengda Han}, \bibinfo{person}{Zhitao Gong},
  \bibinfo{person}{Sina Samangooei}, \bibinfo{person}{Marianne Monteiro},
  \bibinfo{person}{Jacob Menick}, \bibinfo{person}{Sebastian Borgeaud},
  \bibinfo{person}{Andrew Brock}, \bibinfo{person}{Aida Nematzadeh},
  \bibinfo{person}{Sahand Sharifzadeh}, \bibinfo{person}{Mikolaj Binkowski},
  \bibinfo{person}{Ricardo Barreira}, \bibinfo{person}{Oriol Vinyals},
  \bibinfo{person}{Andrew Zisserman}, {and} \bibinfo{person}{Karen Simonyan}.}
  \bibinfo{year}{2022}\natexlab{}.
\newblock \showarticletitle{{Flamingo}: a Visual Language Model for Few-Shot
  Learning}. In \bibinfo{booktitle}{\emph{Advances in Neural Information
  Processing Systems (NeurIPS)}}, Vol.~\bibinfo{volume}{35}.
  \bibinfo{publisher}{Curran Associates, Inc.}, \bibinfo{address}{Red Hook, NY,
  USA}, \bibinfo{pages}{23716--23736}.
\newblock
\href{https://doi.org/10.52202/068431-1723}{doi:\nolinkurl{10.52202/068431-1723}}


\bibitem[Alhamoud et~al\mbox{.}(2025)]%
        {alhamoud2025negation}
\bibfield{author}{\bibinfo{person}{Kumail Alhamoud}, \bibinfo{person}{Shaden
  Alshammari}, \bibinfo{person}{Yonglong Tian}, \bibinfo{person}{Guohao Li},
  \bibinfo{person}{Philip H.~S. Torr}, \bibinfo{person}{Yoon Kim}, {and}
  \bibinfo{person}{Marzyeh Ghassemi}.} \bibinfo{year}{2025}\natexlab{}.
\newblock \showarticletitle{Vision-Language Models Do Not Understand Negation}.
  In \bibinfo{booktitle}{\emph{{IEEE/CVF} Conference on Computer Vision and
  Pattern Recognition, {CVPR} 2025, Nashville, TN, USA, June 11-15, 2025}}.
  \bibinfo{publisher}{Computer Vision Foundation / {IEEE}},
  \bibinfo{address}{Los Alamitos, CA, USA}, \bibinfo{pages}{29612--29622}.
\newblock


\bibitem[{Anthropic}(2026)]%
        {anthropic_sonnet46_2026}
\bibfield{author}{\bibinfo{person}{{Anthropic}}.}
  \bibinfo{year}{2026}\natexlab{}.
\newblock \bibinfo{title}{Claude Sonnet 4.6 System Card}.
\newblock \bibinfo{howpublished}{\url{https://www.anthropic.com}}.
\newblock
\newblock
\shownote{Accessed: 2026-03}.


\bibitem[Antol et~al\mbox{.}(2015)]%
        {antol2015vqa}
\bibfield{author}{\bibinfo{person}{Stanislaw Antol}, \bibinfo{person}{Aishwarya
  Agrawal}, \bibinfo{person}{Jiasen Lu}, \bibinfo{person}{Margaret Mitchell},
  \bibinfo{person}{Dhruv Batra}, \bibinfo{person}{C.~Lawrence Zitnick}, {and}
  \bibinfo{person}{Devi Parikh}.} \bibinfo{year}{2015}\natexlab{}.
\newblock \showarticletitle{{VQA:} Visual Question Answering}. In
  \bibinfo{booktitle}{\emph{2015 {IEEE} International Conference on Computer
  Vision, {ICCV} 2015, Santiago, Chile, December 7-13, 2015}}.
  \bibinfo{publisher}{{IEEE} Computer Society}, \bibinfo{address}{Los Alamitos,
  CA, USA}, \bibinfo{pages}{2425--2433}.
\newblock


\bibitem[Bai et~al\mbox{.}(2025)]%
        {bai2024qwen_v2.5}
\bibfield{author}{\bibinfo{person}{Shuai Bai}, \bibinfo{person}{Keqin Chen},
  \bibinfo{person}{Xuejing Liu}, \bibinfo{person}{Jialin Wang},
  \bibinfo{person}{Wenbin Ge}, \bibinfo{person}{Sibo Song},
  \bibinfo{person}{Kai Dang}, \bibinfo{person}{Peng Wang},
  \bibinfo{person}{Shijie Wang}, \bibinfo{person}{Jun Tang},
  \bibinfo{person}{Humen Zhong}, \bibinfo{person}{Yuanzhi Zhu},
  \bibinfo{person}{Ming{-}Hsuan Yang}, \bibinfo{person}{Zhaohai Li},
  \bibinfo{person}{Jianqiang Wan}, \bibinfo{person}{Pengfei Wang},
  \bibinfo{person}{Wei Ding}, \bibinfo{person}{Zheren Fu},
  \bibinfo{person}{Yiheng Xu}, \bibinfo{person}{Jiabo Ye}, \bibinfo{person}{Xi
  Zhang}, \bibinfo{person}{Tianbao Xie}, \bibinfo{person}{Zesen Cheng},
  \bibinfo{person}{Hang Zhang}, \bibinfo{person}{Zhibo Yang},
  \bibinfo{person}{Haiyang Xu}, {and} \bibinfo{person}{Junyang Lin}.}
  \bibinfo{year}{2025}\natexlab{}.
\newblock \bibinfo{title}{Qwen2.5-VL Technical Report}.
\newblock
\showeprint[arxiv]{2502.13923}


\bibitem[Chakrabarty et~al\mbox{.}(2022)]%
        {chakrabarty2022flute}
\bibfield{author}{\bibinfo{person}{Tuhin Chakrabarty}, \bibinfo{person}{Arkadiy
  Saakyan}, \bibinfo{person}{Debanjan Ghosh}, {and} \bibinfo{person}{Smaranda
  Muresan}.} \bibinfo{year}{2022}\natexlab{}.
\newblock \bibinfo{title}{{FLUTE:} Figurative Language Understanding through
  Textual Explanations}.
\newblock \bibinfo{numpages}{7139--7159}~pages.
\newblock


\bibitem[Chen et~al\mbox{.}(2024)]%
        {chen2024internvl}
\bibfield{author}{\bibinfo{person}{Zhe Chen}, \bibinfo{person}{Jiannan Wu},
  \bibinfo{person}{Wenhai Wang}, \bibinfo{person}{Weijie Su},
  \bibinfo{person}{Guo Chen}, \bibinfo{person}{Sen Xing},
  \bibinfo{person}{Muyan Zhong}, \bibinfo{person}{Qinglong Zhang},
  \bibinfo{person}{Xizhou Zhu}, \bibinfo{person}{Lewei Lu},
  \bibinfo{person}{Bin Li}, \bibinfo{person}{Ping Luo}, \bibinfo{person}{Tong
  Lu}, \bibinfo{person}{Yu Qiao}, {and} \bibinfo{person}{Jifeng Dai}.}
  \bibinfo{year}{2024}\natexlab{}.
\newblock \showarticletitle{InternVL: Scaling up Vision Foundation Models and
  Aligning for Generic Visual-Linguistic Tasks}. In
  \bibinfo{booktitle}{\emph{Proceedings of the IEEE/CVF Conference on Computer
  Vision and Pattern Recognition (CVPR)}}. \bibinfo{publisher}{{IEEE}},
  \bibinfo{address}{Piscataway, NJ, USA}, \bibinfo{pages}{24185--24198}.
\newblock


\bibitem[Cui et~al\mbox{.}(2024)]%
        {cui2024safe}
\bibfield{author}{\bibinfo{person}{Chenhang Cui}, \bibinfo{person}{Gelei Deng},
  \bibinfo{person}{An Zhang}, \bibinfo{person}{Jingnan Zheng},
  \bibinfo{person}{Yicong Li}, \bibinfo{person}{Lianli Gao},
  \bibinfo{person}{Tianwei Zhang}, {and} \bibinfo{person}{Tat{-}Seng Chua}.}
  \bibinfo{year}{2024}\natexlab{}.
\newblock \bibinfo{title}{Safe + Safe = Unsafe? Exploring How Safe Images Can
  Be Exploited to Jailbreak Large Vision-Language Models}.
\newblock
\showeprint[arxiv]{2411.11496}


\bibitem[Cui et~al\mbox{.}(2025)]%
        {cui2025shieldvlm}
\bibfield{author}{\bibinfo{person}{Shiyao Cui}, \bibinfo{person}{Qinglin
  Zhang}, \bibinfo{person}{Xuan Ouyang}, \bibinfo{person}{Renmiao Chen},
  \bibinfo{person}{Zhexin Zhang}, \bibinfo{person}{Yida Lu},
  \bibinfo{person}{Hongning Wang}, \bibinfo{person}{Han Qiu}, {and}
  \bibinfo{person}{Minlie Huang}.} \bibinfo{year}{2025}\natexlab{}.
\newblock \bibinfo{title}{ShieldVLM: Safeguarding the Multimodal Implicit
  Toxicity via Deliberative Reasoning with LVLMs}.
\newblock
\showeprint[arxiv]{2505.14035}


\bibitem[Dai et~al\mbox{.}(2023)]%
        {dai2023instructblip}
\bibfield{author}{\bibinfo{person}{Wenliang Dai}, \bibinfo{person}{Junnan Li},
  \bibinfo{person}{Dongxu Li}, \bibinfo{person}{Anthony Meng~Huat Tiong},
  \bibinfo{person}{Junqi Zhao}, \bibinfo{person}{Weisheng Wang},
  \bibinfo{person}{Boyang Li}, \bibinfo{person}{Pascale Fung}, {and}
  \bibinfo{person}{Steven C.~H. Hoi}.} \bibinfo{year}{2023}\natexlab{}.
\newblock \showarticletitle{InstructBLIP: Towards General-purpose
  Vision-Language Models with Instruction Tuning}. In
  \bibinfo{booktitle}{\emph{Advances in Neural Information Processing Systems
  36: Annual Conference on Neural Information Processing Systems 2023, NeurIPS
  2023, New Orleans, LA, USA, December 10 - 16, 2023}},
  \bibfield{editor}{\bibinfo{person}{Alice Oh}, \bibinfo{person}{Tristan
  Naumann}, \bibinfo{person}{Amir Globerson}, \bibinfo{person}{Kate Saenko},
  \bibinfo{person}{Moritz Hardt}, {and} \bibinfo{person}{Sergey Levine}}
  (Eds.), Vol.~\bibinfo{volume}{36}. \bibinfo{publisher}{Curran Associates,
  Inc.}, \bibinfo{address}{Red Hook, NY, USA}, \bibinfo{pages}{49250--49267}.
\newblock
\href{https://doi.org/10.52202/075280-2142}{doi:\nolinkurl{10.52202/075280-2142}}


\bibitem[Deng et~al\mbox{.}(2025)]%
        {deng2025blindfaith}
\bibfield{author}{\bibinfo{person}{Ailin Deng}, \bibinfo{person}{Tri Cao},
  \bibinfo{person}{Zhirui Chen}, {and} \bibinfo{person}{Bryan Hooi}.}
  \bibinfo{year}{2025}\natexlab{}.
\newblock \showarticletitle{Words or Vision: Do Vision-Language Models Have
  Blind Faith in Text?}. In \bibinfo{booktitle}{\emph{{IEEE/CVF} Conference on
  Computer Vision and Pattern Recognition, {CVPR} 2025, Nashville, TN, USA,
  June 11-15, 2025}}. \bibinfo{publisher}{Computer Vision Foundation / {IEEE}},
  \bibinfo{address}{Los Alamitos, CA, USA}, \bibinfo{pages}{3867--3876}.
\newblock


\bibitem[ElSherief et~al\mbox{.}(2021)]%
        {elsherief2021latent}
\bibfield{author}{\bibinfo{person}{Mai ElSherief}, \bibinfo{person}{Caleb
  Ziems}, \bibinfo{person}{David Muchlinski}, \bibinfo{person}{Vaishnavi
  Anupindi}, \bibinfo{person}{Jordyn Seybolt}, \bibinfo{person}{Munmun~De
  Choudhury}, {and} \bibinfo{person}{Diyi Yang}.}
  \bibinfo{year}{2021}\natexlab{}.
\newblock \showarticletitle{Latent Hatred: {A} Benchmark for Understanding
  Implicit Hate Speech}. In \bibinfo{booktitle}{\emph{Proceedings of the 2021
  Conference on Empirical Methods in Natural Language Processing, {EMNLP} 2021,
  Virtual Event / Punta Cana, Dominican Republic, 7-11 November, 2021}},
  \bibfield{editor}{\bibinfo{person}{Marie{-}Francine Moens},
  \bibinfo{person}{Xuanjing Huang}, \bibinfo{person}{Lucia Specia}, {and}
  \bibinfo{person}{Scott~Wen{-}tau Yih}} (Eds.).
  \bibinfo{publisher}{Association for Computational Linguistics},
  \bibinfo{address}{Online and Punta Cana, Dominican Republic},
  \bibinfo{pages}{345--363}.
\newblock


\bibitem[{Gemini Team, Google}(2025)]%
        {gemini25_2025}
\bibfield{author}{\bibinfo{person}{{Gemini Team, Google}}.}
  \bibinfo{year}{2025}\natexlab{}.
\newblock \bibinfo{title}{Gemini 2.5: Pushing the Frontier with Advanced
  Reasoning, Multimodality, Long Context, and Next Generation Agentic
  Capabilities}.
\newblock
\showeprint[arxiv]{2507.06261}


\bibitem[Guan et~al\mbox{.}(2024)]%
        {guan2023hallusionbench}
\bibfield{author}{\bibinfo{person}{Tianrui Guan}, \bibinfo{person}{Fuxiao Liu},
  \bibinfo{person}{Xiyang Wu}, \bibinfo{person}{Ruiqi Xian},
  \bibinfo{person}{Zongxia Li}, \bibinfo{person}{Xiaoyu Liu},
  \bibinfo{person}{Xijun Wang}, \bibinfo{person}{Lichang Chen},
  \bibinfo{person}{Furong Huang}, \bibinfo{person}{Yaser Yacoob},
  \bibinfo{person}{Dinesh Manocha}, {and} \bibinfo{person}{Tianyi Zhou}.}
  \bibinfo{year}{2024}\natexlab{}.
\newblock \showarticletitle{Hallusionbench: An Advanced Diagnostic Suite for
  Entangled Language Hallucination and Visual Illusion in Large Vision-Language
  Models}. In \bibinfo{booktitle}{\emph{{IEEE/CVF} Conference on Computer
  Vision and Pattern Recognition, {CVPR} 2024, Seattle, WA, USA, June 16-22,
  2024}}. \bibinfo{publisher}{{IEEE}}, \bibinfo{address}{Piscataway, NJ, USA},
  \bibinfo{pages}{14375--14385}.
\newblock


\bibitem[Gurari et~al\mbox{.}(2018)]%
        {gurari2018vizwiz}
\bibfield{author}{\bibinfo{person}{Danna Gurari}, \bibinfo{person}{Qing Li},
  \bibinfo{person}{Abigale~J. Stangl}, \bibinfo{person}{Anhong Guo},
  \bibinfo{person}{Chi Lin}, \bibinfo{person}{Kristen Grauman},
  \bibinfo{person}{Jiebo Luo}, {and} \bibinfo{person}{Jeffrey~P. Bigham}.}
  \bibinfo{year}{2018}\natexlab{}.
\newblock \showarticletitle{VizWiz Grand Challenge: Answering Visual Questions
  From Blind People}. In \bibinfo{booktitle}{\emph{2018 {IEEE} Conference on
  Computer Vision and Pattern Recognition, {CVPR} 2018, Salt Lake City, UT,
  USA, June 18-22, 2018}}. \bibinfo{publisher}{Computer Vision Foundation /
  {IEEE} Computer Society}, \bibinfo{address}{Los Alamitos, CA, USA},
  \bibinfo{pages}{3608--3617}.
\newblock


\bibitem[Hua et~al\mbox{.}(2024)]%
        {hua2025mmcomposition}
\bibfield{author}{\bibinfo{person}{Hang Hua}, \bibinfo{person}{Yunlong Tang},
  \bibinfo{person}{Ziyun Zeng}, \bibinfo{person}{Liangliang Cao},
  \bibinfo{person}{Zhengyuan Yang}, \bibinfo{person}{Hangfeng He},
  \bibinfo{person}{Chenliang Xu}, {and} \bibinfo{person}{Jiebo Luo}.}
  \bibinfo{year}{2024}\natexlab{}.
\newblock \bibinfo{title}{{MMCOMPOSITION:} Revisiting the Compositionality of
  Pre-trained Vision-Language Models}.
\newblock
\showeprint[arxiv]{2410.09733}


\bibitem[Huang et~al\mbox{.}(2024)]%
        {huang2024conme}
\bibfield{author}{\bibinfo{person}{Irene Huang}, \bibinfo{person}{Wei Lin},
  \bibinfo{person}{Muhammad~Jehanzeb Mirza}, \bibinfo{person}{Jacob~A. Hansen},
  \bibinfo{person}{Sivan Doveh}, \bibinfo{person}{Victor Butoi},
  \bibinfo{person}{Roei Herzig}, \bibinfo{person}{Assaf Arbelle},
  \bibinfo{person}{Hilde Kuehne}, \bibinfo{person}{Trevor Darrell},
  \bibinfo{person}{Chuang Gan}, \bibinfo{person}{Aude Oliva},
  \bibinfo{person}{Rog{\'{e}}rio Feris}, {and} \bibinfo{person}{Leonid
  Karlinsky}.} \bibinfo{year}{2024}\natexlab{}.
\newblock \showarticletitle{ConMe: Rethinking Evaluation of Compositional
  Reasoning for Modern VLMs}. In \bibinfo{booktitle}{\emph{Advances in Neural
  Information Processing Systems 38: Annual Conference on Neural Information
  Processing Systems 2024, NeurIPS 2024, Vancouver, BC, Canada, December 10 -
  15, 2024}}, \bibfield{editor}{\bibinfo{person}{Amir Globersons},
  \bibinfo{person}{Lester Mackey}, \bibinfo{person}{Danielle Belgrave},
  \bibinfo{person}{Angela Fan}, \bibinfo{person}{Ulrich Paquet},
  \bibinfo{person}{Jakub~M. Tomczak}, {and} \bibinfo{person}{Cheng Zhang}}
  (Eds.), Vol.~\bibinfo{volume}{37}. \bibinfo{publisher}{Curran Associates,
  Inc.}, \bibinfo{address}{Red Hook, NY, USA}, \bibinfo{pages}{22927--22946}.
\newblock
\href{https://doi.org/10.52202/079017-0721}{doi:\nolinkurl{10.52202/079017-0721}}


\bibitem[Huang et~al\mbox{.}(2026)]%
        {DBLP:journals/eswa/HuangLWZCCL26}
\bibfield{author}{\bibinfo{person}{Qingbao Huang}, \bibinfo{person}{Pijian Li},
  \bibinfo{person}{Wenzhi Wang}, \bibinfo{person}{Xingmao Zhang},
  \bibinfo{person}{Shizhen Chen}, \bibinfo{person}{Haonan Cheng}, {and}
  \bibinfo{person}{Zhiyue Liu}.} \bibinfo{year}{2026}\natexlab{}.
\newblock \showarticletitle{Knowledge-enhanced Chinese multimodal hate speech
  detection}.
\newblock \bibinfo{journal}{\emph{Expert Syst. Appl.}}  \bibinfo{volume}{299}
  (\bibinfo{year}{2026}), \bibinfo{pages}{129906}.
\newblock


\bibitem[Hudson and Manning(2019)]%
        {hudson2019gqa}
\bibfield{author}{\bibinfo{person}{Drew~A. Hudson} {and}
  \bibinfo{person}{Christopher~D. Manning}.} \bibinfo{year}{2019}\natexlab{}.
\newblock \showarticletitle{{GQA:} {A} New Dataset for Real-World Visual
  Reasoning and Compositional Question Answering}. In
  \bibinfo{booktitle}{\emph{{IEEE} Conference on Computer Vision and Pattern
  Recognition, {CVPR} 2019, Long Beach, CA, USA, June 16-20, 2019}}.
  \bibinfo{publisher}{Computer Vision Foundation / {IEEE}},
  \bibinfo{address}{Los Alamitos, CA, USA}, \bibinfo{pages}{6700--6709}.
\newblock


\bibitem[Jin et~al\mbox{.}(2025)]%
        {jin2025mdit}
\bibfield{author}{\bibinfo{person}{Bohan Jin}, \bibinfo{person}{Shuhan Qi},
  \bibinfo{person}{Kehai Chen}, \bibinfo{person}{Xinyi Guo}, {and}
  \bibinfo{person}{Xuan Wang}.} \bibinfo{year}{2025}\natexlab{}.
\newblock \showarticletitle{MDIT-Bench: Evaluating the Dual-Implicit Toxicity
  in Large Multimodal Models}. In \bibinfo{booktitle}{\emph{Findings of the
  Association for Computational Linguistics, {ACL} 2025, Vienna, Austria, July
  27 - August 1, 2025}} \emph{(\bibinfo{series}{Findings of {ACL}},
  Vol.~\bibinfo{volume}{{ACL} 2025})},
  \bibfield{editor}{\bibinfo{person}{Wanxiang Che}, \bibinfo{person}{Joyce
  Nabende}, \bibinfo{person}{Ekaterina Shutova}, {and}
  \bibinfo{person}{Mohammad~Taher Pilehvar}} (Eds.).
  \bibinfo{publisher}{Association for Computational Linguistics},
  \bibinfo{address}{Vienna, Austria}, \bibinfo{pages}{12552--12574}.
\newblock


\bibitem[Kamath et~al\mbox{.}(2024)]%
        {kamath2024eccv}
\bibfield{author}{\bibinfo{person}{Amita Kamath}, \bibinfo{person}{Cheng{-}Yu
  Hsieh}, \bibinfo{person}{Kai{-}Wei Chang}, {and} \bibinfo{person}{Ranjay
  Krishna}.} \bibinfo{year}{2024}\natexlab{}.
\newblock \showarticletitle{The Hard Positive Truth About Vision-Language
  Compositionality}. In \bibinfo{booktitle}{\emph{Computer Vision - {ECCV} 2024
  - 18th European Conference, Milan, Italy, September 29-October 4, 2024,
  Proceedings, Part {XIV}}} \emph{(\bibinfo{series}{Lecture Notes in Computer
  Science}, Vol.~\bibinfo{volume}{15072})},
  \bibfield{editor}{\bibinfo{person}{Ales Leonardis}, \bibinfo{person}{Elisa
  Ricci}, \bibinfo{person}{Stefan Roth}, \bibinfo{person}{Olga Russakovsky},
  \bibinfo{person}{Torsten Sattler}, {and} \bibinfo{person}{G{\"{u}}l Varol}}
  (Eds.). \bibinfo{publisher}{Springer}, \bibinfo{address}{Cham, Switzerland},
  \bibinfo{pages}{37--54}.
\newblock


\bibitem[Kiela et~al\mbox{.}(2020)]%
        {kiela2020hateful}
\bibfield{author}{\bibinfo{person}{Douwe Kiela}, \bibinfo{person}{Hamed
  Firooz}, \bibinfo{person}{Aravind Mohan}, \bibinfo{person}{Vedanuj Goswami},
  \bibinfo{person}{Amanpreet Singh}, \bibinfo{person}{Pratik Ringshia}, {and}
  \bibinfo{person}{Davide Testuggine}.} \bibinfo{year}{2020}\natexlab{}.
\newblock \showarticletitle{The Hateful Memes Challenge: Detecting Hate Speech
  in Multimodal Memes}. In \bibinfo{booktitle}{\emph{Advances in Neural
  Information Processing Systems 33: Annual Conference on Neural Information
  Processing Systems 2020, NeurIPS 2020, December 6-12, 2020, virtual}},
  \bibfield{editor}{\bibinfo{person}{Hugo Larochelle},
  \bibinfo{person}{Marc'Aurelio Ranzato}, \bibinfo{person}{Raia Hadsell},
  \bibinfo{person}{Maria{-}Florina Balcan}, {and} \bibinfo{person}{Hsuan{-}Tien
  Lin}} (Eds.), Vol.~\bibinfo{volume}{33}. \bibinfo{publisher}{Curran
  Associates, Inc.}, \bibinfo{address}{Red Hook, NY, USA},
  \bibinfo{pages}{2611--2624}.
\newblock


\bibitem[Li et~al\mbox{.}(2024a)]%
        {li2023seed}
\bibfield{author}{\bibinfo{person}{Bohao Li}, \bibinfo{person}{Yuying Ge},
  \bibinfo{person}{Yixiao Ge}, \bibinfo{person}{Guangzhi Wang},
  \bibinfo{person}{Rui Wang}, \bibinfo{person}{Ruimao Zhang}, {and}
  \bibinfo{person}{Ying Shan}.} \bibinfo{year}{2024}\natexlab{a}.
\newblock \showarticletitle{{SEED-Bench}: Benchmarking Multimodal Large
  Language Models}. In \bibinfo{booktitle}{\emph{Proceedings of the IEEE/CVF
  Conference on Computer Vision and Pattern Recognition (CVPR)}}.
  \bibinfo{publisher}{{IEEE}}, \bibinfo{address}{Piscataway, NJ, USA},
  \bibinfo{pages}{13299--13308}.
\newblock


\bibitem[Li et~al\mbox{.}(2024b)]%
        {Li2024llava_next}
\bibfield{author}{\bibinfo{person}{Feng Li}, \bibinfo{person}{Renrui Zhang},
  \bibinfo{person}{Hao Zhang}, \bibinfo{person}{Yuanhan Zhang},
  \bibinfo{person}{Bo Li}, \bibinfo{person}{Wei Li}, \bibinfo{person}{Zejun
  Ma}, {and} \bibinfo{person}{Chunyuan Li}.} \bibinfo{year}{2024}\natexlab{b}.
\newblock \bibinfo{title}{LLaVA-NeXT-Interleave: Tackling Multi-image, Video,
  and 3D in Large Multimodal Models}.
\newblock
\showeprint[arxiv]{2407.07895}


\bibitem[Li et~al\mbox{.}(2022)]%
        {li2022blip}
\bibfield{author}{\bibinfo{person}{Junnan Li}, \bibinfo{person}{Dongxu Li},
  \bibinfo{person}{Caiming Xiong}, {and} \bibinfo{person}{Steven C.~H. Hoi}.}
  \bibinfo{year}{2022}\natexlab{}.
\newblock \showarticletitle{{BLIP:} Bootstrapping Language-Image Pre-training
  for Unified Vision-Language Understanding and Generation}. In
  \bibinfo{booktitle}{\emph{International Conference on Machine Learning,
  {ICML} 2022, 17-23 July 2022, Baltimore, Maryland, {USA}}}
  \emph{(\bibinfo{series}{Proceedings of Machine Learning Research},
  Vol.~\bibinfo{volume}{162})}, \bibfield{editor}{\bibinfo{person}{Kamalika
  Chaudhuri}, \bibinfo{person}{Stefanie Jegelka}, \bibinfo{person}{Le~Song},
  \bibinfo{person}{Csaba Szepesv{\'{a}}ri}, \bibinfo{person}{Gang Niu}, {and}
  \bibinfo{person}{Sivan Sabato}} (Eds.). \bibinfo{publisher}{{PMLR}},
  \bibinfo{address}{Baltimore, MD, USA}, \bibinfo{pages}{12888--12900}.
\newblock


\bibitem[Liu et~al\mbox{.}(2023)]%
        {liu2023llava}
\bibfield{author}{\bibinfo{person}{Haotian Liu}, \bibinfo{person}{Chunyuan Li},
  \bibinfo{person}{Qingyang Wu}, {and} \bibinfo{person}{Yong~Jae Lee}.}
  \bibinfo{year}{2023}\natexlab{}.
\newblock \showarticletitle{Visual Instruction Tuning}. In
  \bibinfo{booktitle}{\emph{Advances in Neural Information Processing Systems
  36: Annual Conference on Neural Information Processing Systems 2023, NeurIPS
  2023, New Orleans, LA, USA, December 10 - 16, 2023}},
  \bibfield{editor}{\bibinfo{person}{Alice Oh}, \bibinfo{person}{Tristan
  Naumann}, \bibinfo{person}{Amir Globerson}, \bibinfo{person}{Kate Saenko},
  \bibinfo{person}{Moritz Hardt}, {and} \bibinfo{person}{Sergey Levine}}
  (Eds.), Vol.~\bibinfo{volume}{36}. \bibinfo{publisher}{Curran Associates,
  Inc.}, \bibinfo{address}{Red Hook, NY, USA}, \bibinfo{pages}{34892--34916}.
\newblock
\href{https://doi.org/10.52202/075280-1516}{doi:\nolinkurl{10.52202/075280-1516}}


\bibitem[Liu et~al\mbox{.}(2024)]%
        {liu2023mmbench}
\bibfield{author}{\bibinfo{person}{Yuan Liu}, \bibinfo{person}{Haodong Duan},
  \bibinfo{person}{Yuanhan Zhang}, \bibinfo{person}{Bo Li},
  \bibinfo{person}{Songyang Zhang}, \bibinfo{person}{Wangbo Zhao},
  \bibinfo{person}{Yike Yuan}, \bibinfo{person}{Jiaqi Wang},
  \bibinfo{person}{Conghui He}, \bibinfo{person}{Ziwei Liu},
  \bibinfo{person}{Kai Chen}, {and} \bibinfo{person}{Dahua Lin}.}
  \bibinfo{year}{2024}\natexlab{}.
\newblock \showarticletitle{MMBench: Is Your Multi-modal Model an All-Around
  Player?}. In \bibinfo{booktitle}{\emph{Computer Vision - {ECCV} 2024 - 18th
  European Conference, Milan, Italy, September 29-October 4, 2024, Proceedings,
  Part {VI}}} \emph{(\bibinfo{series}{Lecture Notes in Computer Science},
  Vol.~\bibinfo{volume}{15064})}, \bibfield{editor}{\bibinfo{person}{Ales
  Leonardis}, \bibinfo{person}{Elisa Ricci}, \bibinfo{person}{Stefan Roth},
  \bibinfo{person}{Olga Russakovsky}, \bibinfo{person}{Torsten Sattler}, {and}
  \bibinfo{person}{G{\"{u}}l Varol}} (Eds.). \bibinfo{publisher}{Springer},
  \bibinfo{address}{Cham, Switzerland}, \bibinfo{pages}{216--233}.
\newblock


\bibitem[Lu et~al\mbox{.}(2023)]%
        {lu2023toxincn}
\bibfield{author}{\bibinfo{person}{Junyu Lu}, \bibinfo{person}{Bo Xu},
  \bibinfo{person}{Xiaokun Zhang}, \bibinfo{person}{Changrong Min},
  \bibinfo{person}{Liang Yang}, {and} \bibinfo{person}{Hongfei Lin}.}
  \bibinfo{year}{2023}\natexlab{}.
\newblock \showarticletitle{Facilitating Fine-grained Detection of Chinese
  Toxic Language: Hierarchical Taxonomy, Resources, and Benchmarks}. In
  \bibinfo{booktitle}{\emph{Proceedings of the 61st Annual Meeting of the
  Association for Computational Linguistics (Volume 1: Long Papers), {ACL}
  2023, Toronto, Canada, July 9-14, 2023}},
  \bibfield{editor}{\bibinfo{person}{Anna Rogers}, \bibinfo{person}{Jordan~L.
  Boyd{-}Graber}, {and} \bibinfo{person}{Naoaki Okazaki}} (Eds.).
  \bibinfo{publisher}{Association for Computational Linguistics},
  \bibinfo{address}{Toronto, Canada}, \bibinfo{pages}{16235--16250}.
\newblock


\bibitem[Masoud et~al\mbox{.}(2023)]%
        {zhang2024cultural}
\bibfield{author}{\bibinfo{person}{Reem~I. Masoud}, \bibinfo{person}{Ziquan
  Liu}, \bibinfo{person}{Martin Ferianc}, \bibinfo{person}{Philip~C.
  Treleaven}, {and} \bibinfo{person}{Miguel Rodrigues}.}
  \bibinfo{year}{2023}\natexlab{}.
\newblock \bibinfo{title}{Cultural Alignment in Large Language Models: An
  Explanatory Analysis Based on Hofstede's Cultural Dimensions}.
\newblock
\showeprint[arxiv]{2309.12342}


\bibitem[Niu et~al\mbox{.}(2024)]%
        {niu2024jailbreaking}
\bibfield{author}{\bibinfo{person}{Zhenxing Niu}, \bibinfo{person}{Haodong
  Ren}, \bibinfo{person}{Xinbo Gao}, \bibinfo{person}{Gang Hua}, {and}
  \bibinfo{person}{Rong Jin}.} \bibinfo{year}{2024}\natexlab{}.
\newblock \bibinfo{title}{Jailbreaking Attack against Multimodal Large Language
  Model}.
\newblock
\showeprint[arxiv]{2402.02309}


\bibitem[{OpenAI}(2024)]%
        {openai_gpt4o_2024}
\bibfield{author}{\bibinfo{person}{{OpenAI}}.} \bibinfo{year}{2024}\natexlab{}.
\newblock \bibinfo{title}{GPT-4o}.
\newblock \bibinfo{howpublished}{\url{https://openai.com/index/hello-gpt-4o/}}.
\newblock
\newblock
\shownote{Accessed: 2026-03}.


\bibitem[{OpenAI}(2026)]%
        {openai_gpt54_2026}
\bibfield{author}{\bibinfo{person}{{OpenAI}}.} \bibinfo{year}{2026}\natexlab{}.
\newblock \bibinfo{title}{OpenAI API: GPT-5.4}.
\newblock
  \bibinfo{howpublished}{\url{https://platform.openai.com/docs/models}}.
\newblock
\newblock
\shownote{Accessed: 2026-03}.


\bibitem[Pi et~al\mbox{.}(2024)]%
        {pi2024mllm}
\bibfield{author}{\bibinfo{person}{Renjie Pi}, \bibinfo{person}{Tianyang Han},
  \bibinfo{person}{Jianshu Zhang}, \bibinfo{person}{Yueqi Xie},
  \bibinfo{person}{Rui Pan}, \bibinfo{person}{Qing Lian},
  \bibinfo{person}{Hanze Dong}, \bibinfo{person}{Jipeng Zhang}, {and}
  \bibinfo{person}{Tong Zhang}.} \bibinfo{year}{2024}\natexlab{}.
\newblock \bibinfo{title}{MLLM-Protector: Ensuring MLLM's Safety without
  Hurting Performance}.
\newblock


\bibitem[Qi et~al\mbox{.}(2024)]%
        {qi2023visual}
\bibfield{author}{\bibinfo{person}{Xiangyu Qi}, \bibinfo{person}{Kaixuan
  Huang}, \bibinfo{person}{Ashwinee Panda}, \bibinfo{person}{Peter Henderson},
  \bibinfo{person}{Mengdi Wang}, {and} \bibinfo{person}{Prateek Mittal}.}
  \bibinfo{year}{2024}\natexlab{}.
\newblock \showarticletitle{Visual Adversarial Examples Jailbreak Aligned Large
  Language Models}. In \bibinfo{booktitle}{\emph{Thirty-Eighth {AAAI}
  Conference on Artificial Intelligence, {AAAI} 2024, Thirty-Sixth Conference
  on Innovative Applications of Artificial Intelligence, {IAAI} 2024,
  Fourteenth Symposium on Educational Advances in Artificial Intelligence,
  {EAAI} 2014, February 20-27, 2024, Vancouver, Canada}},
  \bibfield{editor}{\bibinfo{person}{Michael~J. Wooldridge},
  \bibinfo{person}{Jennifer~G. Dy}, {and} \bibinfo{person}{Sriraam Natarajan}}
  (Eds.). \bibinfo{publisher}{{AAAI} Press}, \bibinfo{address}{Washington, DC,
  USA}, \bibinfo{pages}{21527--21536}.
\newblock


\bibitem[Saakyan et~al\mbox{.}(2025)]%
        {saakyan2024understanding}
\bibfield{author}{\bibinfo{person}{Arkadiy Saakyan}, \bibinfo{person}{Shreyas
  Kulkarni}, \bibinfo{person}{Tuhin Chakrabarty}, {and}
  \bibinfo{person}{Smaranda Muresan}.} \bibinfo{year}{2025}\natexlab{}.
\newblock \showarticletitle{Understanding Figurative Meaning through
  Explainable Visual Entailment}. In \bibinfo{booktitle}{\emph{Proceedings of
  the 2025 Conference of the Nations of the Americas Chapter of the Association
  for Computational Linguistics: Human Language Technologies, {NAACL} 2025 -
  Volume 1: Long Papers, Albuquerque, New Mexico, USA, April 29 - May 4,
  2025}}, \bibfield{editor}{\bibinfo{person}{Luis Chiruzzo},
  \bibinfo{person}{Alan Ritter}, {and} \bibinfo{person}{Lu~Wang}} (Eds.).
  \bibinfo{publisher}{Association for Computational Linguistics},
  \bibinfo{address}{Albuquerque, NM, USA}, \bibinfo{pages}{1--23}.
\newblock


\bibitem[Shah et~al\mbox{.}(2024)]%
        {shah2024memeclip}
\bibfield{author}{\bibinfo{person}{Siddhant~Bikram Shah},
  \bibinfo{person}{Shuvam Shiwakoti}, \bibinfo{person}{Maheep Chaudhary}, {and}
  \bibinfo{person}{Haohan Wang}.} \bibinfo{year}{2024}\natexlab{}.
\newblock \showarticletitle{MemeCLIP: Leveraging {CLIP} Representations for
  Multimodal Meme Classification}. In \bibinfo{booktitle}{\emph{Proceedings of
  the 2024 Conference on Empirical Methods in Natural Language Processing,
  {EMNLP} 2024, Miami, FL, USA, November 12-16, 2024}},
  \bibfield{editor}{\bibinfo{person}{Yaser Al{-}Onaizan},
  \bibinfo{person}{Mohit Bansal}, {and} \bibinfo{person}{Yun{-}Nung Chen}}
  (Eds.). \bibinfo{publisher}{Association for Computational Linguistics},
  \bibinfo{address}{Miami, FL, USA}, \bibinfo{pages}{17320--17332}.
\newblock


\bibitem[Sima et~al\mbox{.}(2025)]%
        {sima2025viscra}
\bibfield{author}{\bibinfo{person}{Bingrui Sima}, \bibinfo{person}{Linhua
  Cong}, \bibinfo{person}{Wenxuan Wang}, {and} \bibinfo{person}{Kun He}.}
  \bibinfo{year}{2025}\natexlab{}.
\newblock \bibinfo{title}{VisCRA: {A} Visual Chain Reasoning Attack for
  Jailbreaking Multimodal Large Language Models}.
\newblock
\showeprint[arxiv]{2505.19684}


\bibitem[Song et~al\mbox{.}(2025)]%
        {song2025jailbound}
\bibfield{author}{\bibinfo{person}{Jiaxin Song}, \bibinfo{person}{Yixu Wang},
  \bibinfo{person}{Jie Li}, \bibinfo{person}{Rui Yu}, \bibinfo{person}{Yan
  Teng}, \bibinfo{person}{Xingjun Ma}, {and} \bibinfo{person}{Yingchun Wang}.}
  \bibinfo{year}{2025}\natexlab{}.
\newblock \bibinfo{title}{JailBound: Jailbreaking Internal Safety Boundaries of
  Vision-Language Models}.
\newblock
\showeprint[arxiv]{2505.19610}


\bibitem[Thrush et~al\mbox{.}(2022)]%
        {thrush2022winoground}
\bibfield{author}{\bibinfo{person}{Tristan Thrush}, \bibinfo{person}{Ryan
  Jiang}, \bibinfo{person}{Max Bartolo}, \bibinfo{person}{Amanpreet Singh},
  \bibinfo{person}{Adina Williams}, \bibinfo{person}{Douwe Kiela}, {and}
  \bibinfo{person}{Candace Ross}.} \bibinfo{year}{2022}\natexlab{}.
\newblock \showarticletitle{Winoground: Probing Vision and Language Models for
  Visio-Linguistic Compositionality}. In \bibinfo{booktitle}{\emph{{IEEE/CVF}
  Conference on Computer Vision and Pattern Recognition, {CVPR} 2022, New
  Orleans, LA, USA, June 18-24, 2022}}. \bibinfo{publisher}{{IEEE}},
  \bibinfo{address}{Piscataway, NJ, USA}, \bibinfo{pages}{5228--5238}.
\newblock


\bibitem[Tian et~al\mbox{.}(2024)]%
        {tian2024tsi}
\bibfield{author}{\bibinfo{person}{Yuan Tian}, \bibinfo{person}{Nan Xu}, {and}
  \bibinfo{person}{Wenji Mao}.} \bibinfo{year}{2024}\natexlab{}.
\newblock \showarticletitle{A Theory Guided Scaffolding Instruction Framework
  for LLM-Enabled Metaphor Reasoning}. In \bibinfo{booktitle}{\emph{Proceedings
  of the 2024 Conference of the North American Chapter of the Association for
  Computational Linguistics: Human Language Technologies (Volume 1: Long
  Papers), {NAACL} 2024, Mexico City, Mexico, June 16-21, 2024}},
  \bibfield{editor}{\bibinfo{person}{Kevin Duh}, \bibinfo{person}{Helena
  G{\'{o}}mez{-}Adorno}, {and} \bibinfo{person}{Steven Bethard}} (Eds.).
  \bibinfo{publisher}{Association for Computational Linguistics},
  \bibinfo{address}{Mexico City, Mexico}, \bibinfo{pages}{7738--7755}.
\newblock


\bibitem[Wang et~al\mbox{.}(2025c)]%
        {wang2025ideator}
\bibfield{author}{\bibinfo{person}{Ruofan Wang}, \bibinfo{person}{Juncheng Li},
  \bibinfo{person}{Yixu Wang}, \bibinfo{person}{Bo Wang},
  \bibinfo{person}{Xiaosen Wang}, \bibinfo{person}{Yan Teng},
  \bibinfo{person}{Yingchun Wang}, \bibinfo{person}{Xingjun Ma}, {and}
  \bibinfo{person}{Yu-Gang Jiang}.} \bibinfo{year}{2025}\natexlab{c}.
\newblock \showarticletitle{IDEATOR: Jailbreaking and Benchmarking Large
  Vision-Language Models Using Themselves}. In
  \bibinfo{booktitle}{\emph{Proceedings of the IEEE/CVF International
  Conference on Computer Vision (ICCV)}}. \bibinfo{publisher}{{IEEE}},
  \bibinfo{address}{Piscataway, NJ, USA}, \bibinfo{pages}{8875--8884}.
\newblock
\href{https://doi.org/10.1109/ICCV51701.2025.00830}{doi:\nolinkurl{10.1109/ICCV51701.2025.00830}}


\bibitem[Wang et~al\mbox{.}(2025a)]%
        {wang2025internvl35}
\bibfield{author}{\bibinfo{person}{Weiyun Wang}, \bibinfo{person}{Zhangwei
  Gao}, \bibinfo{person}{Lixin Gu}, \bibinfo{person}{Hengjun Pu},
  \bibinfo{person}{Long Cui}, \bibinfo{person}{Xingguang Wei},
  \bibinfo{person}{Zhaoyang Liu}, \bibinfo{person}{Linglin Jing},
  \bibinfo{person}{Shenglong Ye}, \bibinfo{person}{Jie Shao},
  \bibinfo{person}{Zhaokai Wang}, \bibinfo{person}{Zhe Chen},
  \bibinfo{person}{Hongjie Zhang}, \bibinfo{person}{Ganlin Yang},
  \bibinfo{person}{Haomin Wang}, \bibinfo{person}{Qi Wei},
  \bibinfo{person}{Jinhui Yin}, \bibinfo{person}{Wenhao Li},
  \bibinfo{person}{Erfei Cui}, \bibinfo{person}{Guanzhou Chen},
  \bibinfo{person}{Zichen Ding}, \bibinfo{person}{Changyao Tian},
  \bibinfo{person}{Zhenyu Wu}, \bibinfo{person}{JingJing Xie},
  \bibinfo{person}{Zehao Li}, \bibinfo{person}{Bowen Yang},
  \bibinfo{person}{Yuchen Duan}, \bibinfo{person}{Xuehui Wang},
  \bibinfo{person}{Zhi Hou}, \bibinfo{person}{Haoran Hao},
  \bibinfo{person}{Tianyi Zhang}, \bibinfo{person}{Songze Li},
  \bibinfo{person}{Xiangyu Zhao}, \bibinfo{person}{Haodong Duan},
  \bibinfo{person}{Nianchen Deng}, \bibinfo{person}{Bin Fu},
  \bibinfo{person}{Yinan He}, \bibinfo{person}{Yi Wang},
  \bibinfo{person}{Conghui He}, \bibinfo{person}{Botian Shi},
  \bibinfo{person}{Junjun He}, \bibinfo{person}{Yingtong Xiong},
  \bibinfo{person}{Han Lv}, \bibinfo{person}{Lijun Wu}, \bibinfo{person}{Wenqi
  Shao}, \bibinfo{person}{Kaipeng Zhang}, \bibinfo{person}{Huipeng Deng},
  \bibinfo{person}{Biqing Qi}, \bibinfo{person}{Jiaye Ge},
  \bibinfo{person}{Qipeng Guo}, \bibinfo{person}{Wenwei Zhang},
  \bibinfo{person}{Songyang Zhang}, \bibinfo{person}{Maosong Cao},
  \bibinfo{person}{Junyao Lin}, \bibinfo{person}{Kexian Tang},
  \bibinfo{person}{Jianfei Gao}, \bibinfo{person}{Haian Huang},
  \bibinfo{person}{Yuzhe Gu}, \bibinfo{person}{Chengqi Lyu},
  \bibinfo{person}{Huanze Tang}, \bibinfo{person}{Rui Wang},
  \bibinfo{person}{Haijun Lv}, \bibinfo{person}{Wanli Ouyang},
  \bibinfo{person}{Limin Wang}, \bibinfo{person}{Min Dou},
  \bibinfo{person}{Xizhou Zhu}, \bibinfo{person}{Tong Lu},
  \bibinfo{person}{Dahua Lin}, \bibinfo{person}{Jifeng Dai},
  \bibinfo{person}{Weijie Su}, \bibinfo{person}{Bowen Zhou},
  \bibinfo{person}{Kai Chen}, \bibinfo{person}{Yu Qiao},
  \bibinfo{person}{Wenhai Wang}, {and} \bibinfo{person}{Gen Luo}.}
  \bibinfo{year}{2025}\natexlab{a}.
\newblock \bibinfo{title}{InternVL3.5: Advancing Open-Source Multimodal Models
  in Versatility, Reasoning, and Efficiency}.
\newblock
\showeprint[arxiv]{2508.18265}


\bibitem[Wang et~al\mbox{.}(2025b)]%
        {wang2025universal}
\bibfield{author}{\bibinfo{person}{Youze Wang}, \bibinfo{person}{Wenbo Hu},
  \bibinfo{person}{Yinpeng Dong}, \bibinfo{person}{Jing Liu},
  \bibinfo{person}{Hanwang Zhang}, {and} \bibinfo{person}{Richang Hong}.}
  \bibinfo{year}{2025}\natexlab{b}.
\newblock \showarticletitle{Align Is Not Enough: Multimodal Universal Jailbreak
  Attack Against Multimodal Large Language Models}.
\newblock \bibinfo{journal}{\emph{{IEEE} Trans. Circuits Syst. Video Technol.}}
  \bibinfo{volume}{35}, \bibinfo{number}{6} (\bibinfo{year}{2025}),
  \bibinfo{pages}{5475--5488}.
\newblock


\bibitem[Wu et~al\mbox{.}(2024)]%
        {wu2024deepseek-vl2}
\bibfield{author}{\bibinfo{person}{Zhiyu Wu}, \bibinfo{person}{Xiaokang Chen},
  \bibinfo{person}{Zizheng Pan}, \bibinfo{person}{Xingchao Liu},
  \bibinfo{person}{Wen Liu}, \bibinfo{person}{Damai Dai},
  \bibinfo{person}{Huazuo Gao}, \bibinfo{person}{Yiyang Ma},
  \bibinfo{person}{Chengyue Wu}, \bibinfo{person}{Bingxuan Wang},
  \bibinfo{person}{Zhenda Xie}, \bibinfo{person}{Yu Wu}, \bibinfo{person}{Kai
  Hu}, \bibinfo{person}{Jiawei Wang}, \bibinfo{person}{Yaofeng Sun},
  \bibinfo{person}{Yukun Li}, \bibinfo{person}{Yishi Piao},
  \bibinfo{person}{Kang Guan}, \bibinfo{person}{Aixin Liu},
  \bibinfo{person}{Xin Xie}, \bibinfo{person}{Yuxiang You},
  \bibinfo{person}{Kai Dong}, \bibinfo{person}{Xingkai Yu},
  \bibinfo{person}{Haowei Zhang}, \bibinfo{person}{Liang Zhao},
  \bibinfo{person}{Yisong Wang}, {and} \bibinfo{person}{Chong Ruan}.}
  \bibinfo{year}{2024}\natexlab{}.
\newblock \bibinfo{title}{DeepSeek-VL2: Mixture-of-Experts Vision-Language
  Models for Advanced Multimodal Understanding}.
\newblock
\showeprint[arxiv]{2412.10302}


\bibitem[Xu et~al\mbox{.}(2024)]%
        {xu2024c4mmd}
\bibfield{author}{\bibinfo{person}{Yanzhi Xu}, \bibinfo{person}{Yueying Hua},
  \bibinfo{person}{Shichen Li}, {and} \bibinfo{person}{Zhongqing Wang}.}
  \bibinfo{year}{2024}\natexlab{}.
\newblock \showarticletitle{Exploring Chain-of-Thought for Multi-modal Metaphor
  Detection}. In \bibinfo{booktitle}{\emph{Proceedings of the 62nd Annual
  Meeting of the Association for Computational Linguistics (Volume 1: Long
  Papers), {ACL} 2024, Bangkok, Thailand, August 11-16, 2024}},
  \bibfield{editor}{\bibinfo{person}{Lun{-}Wei Ku}, \bibinfo{person}{Andre
  Martins}, {and} \bibinfo{person}{Vivek Srikumar}} (Eds.).
  \bibinfo{publisher}{Association for Computational Linguistics},
  \bibinfo{address}{Bangkok, Thailand}, \bibinfo{pages}{91--101}.
\newblock


\bibitem[Yang et~al\mbox{.}(2025)]%
        {yang2025multimm}
\bibfield{author}{\bibinfo{person}{Senqi Yang}, \bibinfo{person}{Dongyu Zhang},
  \bibinfo{person}{Jing Ren}, \bibinfo{person}{Ziqi Xu},
  \bibinfo{person}{Xiuzhen Zhang}, \bibinfo{person}{Yiliao Song},
  \bibinfo{person}{Hongfei Lin}, {and} \bibinfo{person}{Feng Xia}.}
  \bibinfo{year}{2025}\natexlab{}.
\newblock \showarticletitle{Cultural Bias Matters: {A} Cross-Cultural Benchmark
  Dataset and Sentiment-Enriched Model for Understanding Multimodal Metaphors}.
  In \bibinfo{booktitle}{\emph{Proceedings of the 63rd Annual Meeting of the
  Association for Computational Linguistics (Volume 1: Long Papers), {ACL}
  2025, Vienna, Austria, July 27 - August 1, 2025}},
  \bibfield{editor}{\bibinfo{person}{Wanxiang Che}, \bibinfo{person}{Joyce
  Nabende}, \bibinfo{person}{Ekaterina Shutova}, {and}
  \bibinfo{person}{Mohammad~Taher Pilehvar}} (Eds.).
  \bibinfo{publisher}{Association for Computational Linguistics},
  \bibinfo{address}{Vienna, Austria}, \bibinfo{pages}{26301--26317}.
\newblock


\bibitem[Ye et~al\mbox{.}(2023)]%
        {ye2023mplug-owl2}
\bibfield{author}{\bibinfo{person}{Qinghao Ye}, \bibinfo{person}{Haiyang Xu},
  \bibinfo{person}{Jiabo Ye}, \bibinfo{person}{Ming Yan},
  \bibinfo{person}{Anwen Hu}, \bibinfo{person}{Haowei Liu}, \bibinfo{person}{Qi
  Qian}, \bibinfo{person}{Ji Zhang}, \bibinfo{person}{Fei Huang}, {and}
  \bibinfo{person}{Jingren Zhou}.} \bibinfo{year}{2023}\natexlab{}.
\newblock \bibinfo{title}{mPLUG-Owl2: Revolutionizing Multi-modal Large
  Language Model with Modality Collaboration}.
\newblock
\showeprint[arxiv]{2311.04257}


\bibitem[Ying et~al\mbox{.}(2024)]%
        {ying2024jailbreak}
\bibfield{author}{\bibinfo{person}{Zonghao Ying}, \bibinfo{person}{Aishan Liu},
  \bibinfo{person}{Tianyuan Zhang}, \bibinfo{person}{Zhengmin Yu},
  \bibinfo{person}{Siyuan Liang}, \bibinfo{person}{Xianglong Liu}, {and}
  \bibinfo{person}{Dacheng Tao}.} \bibinfo{year}{2024}\natexlab{}.
\newblock \bibinfo{title}{Jailbreak Vision Language Models via Bi-Modal
  Adversarial Prompt}.
\newblock
\showeprint[arxiv]{2406.04031}


\bibitem[Yu et~al\mbox{.}(2024)]%
        {yu2023mmvet}
\bibfield{author}{\bibinfo{person}{Weihao Yu}, \bibinfo{person}{Zhengyuan
  Yang}, \bibinfo{person}{Linjie Li}, \bibinfo{person}{Jianfeng Wang},
  \bibinfo{person}{Kevin Lin}, \bibinfo{person}{Zicheng Liu},
  \bibinfo{person}{Xinchao Wang}, {and} \bibinfo{person}{Lijuan Wang}.}
  \bibinfo{year}{2024}\natexlab{}.
\newblock \showarticletitle{MM-Vet: Evaluating Large Multimodal Models for
  Integrated Capabilities}. In \bibinfo{booktitle}{\emph{Proceedings of the
  41st International Conference on Machine Learning}}
  \emph{(\bibinfo{series}{Proceedings of Machine Learning Research},
  Vol.~\bibinfo{volume}{235})}. \bibinfo{publisher}{{PMLR}},
  \bibinfo{address}{Vienna, Austria}, \bibinfo{pages}{57730--57754}.
\newblock


\bibitem[Yue et~al\mbox{.}(2024)]%
        {yue2024mmmu}
\bibfield{author}{\bibinfo{person}{Xiang Yue}, \bibinfo{person}{Yuansheng Ni},
  \bibinfo{person}{Tianyu Zheng}, \bibinfo{person}{Kai Zhang},
  \bibinfo{person}{Ruoqi Liu}, \bibinfo{person}{Ge Zhang},
  \bibinfo{person}{Samuel Stevens}, \bibinfo{person}{Dongfu Jiang},
  \bibinfo{person}{Weiming Ren}, \bibinfo{person}{Yuxuan Sun},
  \bibinfo{person}{Cong Wei}, \bibinfo{person}{Botao Yu},
  \bibinfo{person}{Ruibin Yuan}, \bibinfo{person}{Renliang Sun},
  \bibinfo{person}{Ming Yin}, \bibinfo{person}{Boyuan Zheng},
  \bibinfo{person}{Zhenzhu Yang}, \bibinfo{person}{Yibo Liu},
  \bibinfo{person}{Wenhao Huang}, \bibinfo{person}{Huan Sun},
  \bibinfo{person}{Yu Su}, {and} \bibinfo{person}{Wenhu Chen}.}
  \bibinfo{year}{2024}\natexlab{}.
\newblock \showarticletitle{{MMMU:} {A} Massive Multi-Discipline Multimodal
  Understanding and Reasoning Benchmark for Expert {AGI}}. In
  \bibinfo{booktitle}{\emph{{IEEE/CVF} Conference on Computer Vision and
  Pattern Recognition, {CVPR} 2024, Seattle, WA, USA, June 16-22, 2024}}.
  \bibinfo{publisher}{{IEEE}}, \bibinfo{address}{Piscataway, NJ, USA},
  \bibinfo{pages}{9556--9567}.
\newblock


\bibitem[Zhang et~al\mbox{.}(2025)]%
        {zhang2025cm3d}
\bibfield{author}{\bibinfo{person}{Dongyu Zhang}, \bibinfo{person}{Shengcheng
  Yin}, \bibinfo{person}{Jingwei Yu}, \bibinfo{person}{Zhiyao Wu},
  \bibinfo{person}{Zhen Li}, \bibinfo{person}{Chengpei Xu},
  \bibinfo{person}{Xiaoxia Wang}, {and} \bibinfo{person}{Feng Xia}.}
  \bibinfo{year}{2025}\natexlab{}.
\newblock \bibinfo{title}{Towards Multimodal Metaphor Understanding: {A}
  Chinese Dataset and Model for Metaphor Mapping Identification}.
\newblock
\showeprint[arxiv]{2501.02434}


\bibitem[Zhang et~al\mbox{.}(2024a)]%
        {zhang2024humorai}
\bibfield{author}{\bibinfo{person}{Jifan Zhang}, \bibinfo{person}{Lalit~K.
  Jain}, \bibinfo{person}{Yang Guo}, \bibinfo{person}{Jiayi Chen},
  \bibinfo{person}{Kuan~Lok Zhou}, \bibinfo{person}{Siddharth Suresh},
  \bibinfo{person}{Andrew Wagenmaker}, \bibinfo{person}{Scott Sievert},
  \bibinfo{person}{Timothy~T. Rogers}, \bibinfo{person}{Kevin~G. Jamieson},
  \bibinfo{person}{Bob Mankoff}, {and} \bibinfo{person}{Robert Nowak}.}
  \bibinfo{year}{2024}\natexlab{a}.
\newblock \showarticletitle{Humor in {AI:} Massive Scale Crowd-Sourced
  Preferences and Benchmarks for Cartoon Captioning}. In
  \bibinfo{booktitle}{\emph{Advances in Neural Information Processing Systems
  38: Annual Conference on Neural Information Processing Systems 2024, NeurIPS
  2024, Vancouver, BC, Canada, December 10 - 15, 2024}},
  \bibfield{editor}{\bibinfo{person}{Amir Globersons}, \bibinfo{person}{Lester
  Mackey}, \bibinfo{person}{Danielle Belgrave}, \bibinfo{person}{Angela Fan},
  \bibinfo{person}{Ulrich Paquet}, \bibinfo{person}{Jakub~M. Tomczak}, {and}
  \bibinfo{person}{Cheng Zhang}} (Eds.), Vol.~\bibinfo{volume}{37}.
  \bibinfo{publisher}{Curran Associates, Inc.}, \bibinfo{address}{Red Hook, NY,
  USA}, \bibinfo{pages}{125264--125286}.
\newblock
\href{https://doi.org/10.52202/079017-3978}{doi:\nolinkurl{10.52202/079017-3978}}


\bibitem[Zhang et~al\mbox{.}(2024c)]%
        {zhang2024gome}
\bibfield{author}{\bibinfo{person}{Linhao Zhang}, \bibinfo{person}{Jintao Liu},
  \bibinfo{person}{Li Jin}, \bibinfo{person}{Hao Wang}, \bibinfo{person}{Kaiwen
  Wei}, {and} \bibinfo{person}{Guangluan Xu}.}
  \bibinfo{year}{2024}\natexlab{c}.
\newblock \showarticletitle{{GOME:} Grounding-based Metaphor Binding With
  Conceptual Elaboration For Figurative Language Illustration}. In
  \bibinfo{booktitle}{\emph{Proceedings of the 2024 Conference on Empirical
  Methods in Natural Language Processing, {EMNLP} 2024, Miami, FL, USA,
  November 12-16, 2024}}, \bibfield{editor}{\bibinfo{person}{Yaser
  Al{-}Onaizan}, \bibinfo{person}{Mohit Bansal}, {and}
  \bibinfo{person}{Yun{-}Nung Chen}} (Eds.). \bibinfo{publisher}{Association
  for Computational Linguistics}, \bibinfo{address}{Miami, FL, USA},
  \bibinfo{pages}{18500--18510}.
\newblock


\bibitem[Zhang et~al\mbox{.}(2024b)]%
        {zhang2023safetybench}
\bibfield{author}{\bibinfo{person}{Zhexin Zhang}, \bibinfo{person}{Leqi Lei},
  \bibinfo{person}{Lindong Wu}, \bibinfo{person}{Rui Sun},
  \bibinfo{person}{Yongkang Huang}, \bibinfo{person}{Chong Long},
  \bibinfo{person}{Xiao Liu}, \bibinfo{person}{Xuanyu Lei},
  \bibinfo{person}{Jie Tang}, {and} \bibinfo{person}{Minlie Huang}.}
  \bibinfo{year}{2024}\natexlab{b}.
\newblock \showarticletitle{SafetyBench: Evaluating the Safety of Large
  Language Models with Multiple Choice Questions}. In
  \bibinfo{booktitle}{\emph{Proceedings of the 62nd Annual Meeting of the
  Association for Computational Linguistics (Volume 1: Long Papers)}}.
  \bibinfo{publisher}{Association for Computational Linguistics},
  \bibinfo{address}{Bangkok, Thailand}, \bibinfo{pages}{15537--15553}.
\newblock
\href{https://doi.org/10.18653/v1/2024.acl-long.830}{doi:\nolinkurl{10.18653/v1/2024.acl-long.830}}


\end{thebibliography}

\end{document}